\documentclass{article}

\usepackage{arxiv}
\providecommand{\headeright}{}
\renewcommand{\headeright}{}
\usepackage{xcolor}
\usepackage[utf8]{inputenc} 
\usepackage[T1]{fontenc}    
\usepackage{hyperref}       
\usepackage{url}            
\usepackage{booktabs}       
\usepackage{amsfonts}       
\usepackage{nicefrac}       
\usepackage{microtype}      
\usepackage{amsmath}        
\usepackage{lipsum}		
\usepackage{graphicx}
\usepackage{doi}
\usepackage{cancel}
\usepackage{amssymb}
\PassOptionsToPackage{numbers,sort&compress}{natbib}
\usepackage{natbib}
\usepackage{bm}
\usepackage{comment}
\title{A Unified Dynamical Description of Maximum Energy Saturation in Plasma-Sheath-Accelerated Ions}

\begin{document}

\maketitle
\vspace{-0.5em}
\begin{center}
\textbf{Francesco Mirani}$^{1}$,
\textbf{Kevin Ambrogioni}$^{1*}$,
\textbf{Francesco Albertini}$^{1,2}$,
\textbf{Marta Galbiati}$^{1,3}$,
\textbf{Matteo Passoni}$^{1}$,
\textbf{Alessandro Maffini}$^{1,*}$
\vspace{0.7em}

{\small
$^{1}$Department of Energy, Politecnico di Milano,
20156 Milano, Italy}

{\small
$^{2}$FNSPE, Czech Technical University in Prague, Brehova 7, Praha 1, Czechia}

{\small
$^{3}$Laboratoire pour l'Utilisation des Lasers Intenses, CNRS, École Polytechnique, CEA, Sorbonne Université,\\
Institut Polytechnique de Paris, 91128 Palaiseau, France}

\vspace{0.4em}

{\small
$^{*}$Corresponding authors:
\href{mailto:kevin.ambrogioni@polimi.it}
{\nolinkurl{kevin.ambrogioni@polimi.it}};
\href{mailto:alessandro.maffini@polimi.it}
{\nolinkurl{alessandro.maffini@polimi.it}}}

\end{center}

\vspace{1em}

\begin{abstract}
Predicting the maximum ion energy in Target Normal Sheath Acceleration (TNSA) is a long-standing problem, since the mechanism that limits the conversion of electron energy into ion acceleration remains still unclear. Here, we show that the adiabatic quasi-neutral plasma expansion depicts TNSA, and we identify the mechanism governing ion-energy saturation through a dynamical closure. Our closure matches the characteristic timescales of electron-energy redistribution and ion response, relating the maximum ion energy $E_{\max}$ to the initial electron temperature $T_{e,0}$ solely through the particle masses and charges. For protons, it yields $E_{\max}=W(m_p/m_e)\,T_{e,0}\simeq5.76\,T_{e,0}$, where $m_p$ and $m_e$ are the proton and electron masses and $W$ is the Lambert function. A complementary quasi-static construction recovers the same relation, linking the expansion and sheath descriptions. We verify this prediction through kinetic simulations and 530 experimental spectra from the literature. This approach lays the ground for investigating ion-energy saturation in diverse laser-produced, space and astrophysical plasmas.
\end{abstract}

\section{Introduction}
Since the beginning of the 2000s, a novel approach to ion acceleration based on laser interaction with matter has appeared as a possible alternative to conventional accelerators. The most established, robust laser-driven mechanism utilized nowadays for ion acceleration is the Target Normal Sheath Acceleration (TNSA) \cite{daido2012review, macchi2013ion}. In this scheme, an ultrashort laser pulse interacting with a thin solid foil heats up electrons on the front surface, which, after crossing the target, build up a charge-separation sheath at its rear side. At the target back surface, fields approaching TV/m accelerate ions into an ultrashort beam having high brightness and low emittance. These properties make laser-driven ion beams interesting for proton radiography \cite{mackinnon2006proton, borghesi2008laser}, radioisotope production \cite{sun2021production, maffini2023laser}, fusion energy production \cite{honrubia2015ion}, high-energy-density-matter studies \cite{patel2003isochoric, malko2022proton}, pulsed and compact neutron sources \cite{roth2013bright, mirani2023laser}, material analysis \cite{passoni2020advanced, mirani2021integrated, barberio2017laser} and biomedical irradiation for flash hadron-therapy \cite{kroll2022tumour}, which might benefit from both the compact acceleration scheme and the ultrashort timescale of the source. 

In this context, having a predictive description of the ion acceleration process becomes essential for the practical application of these sources. How is the absorbed energy transferred from electrons to ions? The answer to this question is what determines the properties of the TNSA-accelerated ion bunches: specifically, their quasi-exponential ion energy spectrum and their cutoff energy $E_{\max}$. The leading models either depict TNSA as a collective plasma expansion or as an ion acceleration in a quasi-static sheath, generally providing two completely separate interpretation frameworks. In quasi-neutral plasma-expansion models, the initial electron temperature $T_{e,0}$ sets the characteristic ion energy scale \cite{MoraPellat1979, mora2003plasma, DorozhkinaSemenov1998, Kovalev2002, Mora2005Gaussian, Mora2005ThinFoil, MurakamiBasko2006}, and, under the hypothesis of constant $T_{e,0}$ \cite{mora2003plasma}, a prescribed acceleration time is needed to obtain a finite $E_{\max}$ \cite{fuchs2006laser}. Conversely, quasi-static models relate the proton spectrum to the sheath potential generated by the heated electron population and to the initial ion spatial distribution, without self-consistently accounting for the effect of ion expansion on the potential \cite{PassoniLontano2004, LontanoPassoni2006, PassoniLontano2008, Schreiber2006}. Yet, after more than two decades of research, theoretical descriptions still disagree on the origin of the broad ion energy distribution and the mechanism that sets its high-energy cut-off, whilst predictions as yet heavily rely on semi-empirical and statistically inferred scaling laws \cite{robson2007scaling, zeil2010scaling, zimmer2021analysis}. The missing element is a dynamical principle that connects the hot-electron population to the shape and cut-off of the ion spectrum, clarifying which aspects of this relationship depend on the specific laser and target parameters and which represent intrinsic, universal features of the TNSA process.

Here, we establish a unified analytical description of TNSA, starting from the hot-electron population produced by the laser, irrespective of the electron heating process involved. We show that collisionless adiabatic expansion \cite{MurakamiBasko2006} accounts for the plasma density evolution, electron cooling and ion spectral distribution, while a new intrinsic dynamical condition selects the finite maximum energy. For the proton component driven by the hot electrons, the asymptotic spectrum and its end point yield
\[
dN/dE\propto E^{-1/2}\exp{\left(-E/T_{e,0}\right)}
\text{\cite{MurakamiBasko2006}}\,, \quad 
E_{\max}=W(m_p/m_e)\,T_{e,0}\simeq5.76\,T_{e,0},
\]
where $m_p$ and $m_e$ are the proton and electron masses, respectively, and $W$ is the Lambert W function. A single electron energy scale thence determines the spectral shape and end point, and the ratio $E_{\max}/T_{e,0}$ is fixed by particle properties alone. No fitted coefficient or prescribed acceleration time is required, hence elucidating the underpinning physical mechanisms. Saturation emerges when cooling electrons can no longer redistribute energy across the expanding plasma faster than the ions respond. A quasi-static construction recovers the same relation, revealing the common physical limit beneath the sheath and expansion pictures. We test this framework with multi-dimensional particle-in-cell (PIC) \cite{birdsall2018plasma} simulations that resolve the plasma evolution and vary laser intensity, pulse duration, target thickness, ion species, and electron mass. We then compare our prediction with 530 published proton spectra from 180 articles, spanning more than six orders of magnitude in laser intensity. The fitted experimental energy-temperature ratio is $5.660\pm0.078$, just 1.8\% below the analytical prediction. Together, these results explain the connection between the initial hot-electron population and the final TNSA spectrum, unifying ion dynamics, spectral properties and energy saturation into a single universal predictive framework.

The physical significance of our results extends beyond laser-driven accelerators. After more than six decades of research in plasma expansion into vacuum \cite{gurevich1966self, crow1975expansion, denavit1979collisionless}, how the electron energy initially stored in the plasma determines $E_{\max}$ persists as a problem that matters in space and astrophysical plasmas (e.g., planetary wakes, ambipolar ion outflows, cometary plasma and solar wind) \cite{samir1983expansion, ogilvie1996observations,singh1982numerical, yau2007polar, eriksson2026analytic, parker1958dynamics, timar2024response}, in the development and engineering of plasma thrusters \cite{lafleur2015electron} and in laser-driven ablation flows \cite{Murakami2005LimitedMass, gurlui2008experimental, bayerle2018sn} also in the limit of complete charge separation (e.g., Coulomb explosion) \cite{murakami2008nanocluster}. By connecting electron-energy redistribution, collective ion motion, and particle properties, our theory addresses the broader question of what sets the maximum ion energy in collisionless plasma expansion, providing a framework with a more universal significance. This result therefore links a predictive theory of laser-driven ion acceleration to the wider physical branch of energy transfer and saturation in expanding collisionless plasmas.

\section{Model results}
The theoretical framework combines complementary descriptions of the quasi-neutral bulk expansion and of the non-neutral plasma–vacuum interface. In Section \ref{sec:Adiabatic_Model}, the bulk evolution is described using a one-dimensional self-similar fluid model for a finite plasma with cold ions and spatially uniform, adiabatically cooling electrons. This model predicts the density evolution, electron-temperature decrease and asymptotic ion-energy spectrum, while matching the quasi-neutral solution to the electron sheath provides a time-dependent estimate of the ion-front energy that does not, by itself, select a finite asymptotic state. In Section \ref{sec:Model_Closure}, we provide a closure to the expansion model by comparing the characteristic timescales of electron-energy redistribution and ion response. A complementary quasi-static description of the plasma–vacuum interface then provides a local interpretation of the same saturation condition in terms of the electron population that remains capable of sustaining the sheath potential.
\subsection{One-dimensional adiabatic quasi-neutral plasma expansion}\label{sec:Adiabatic_Model}
\begin{figure}[!t]
    \centering
    \includegraphics[width=0.8\textwidth]{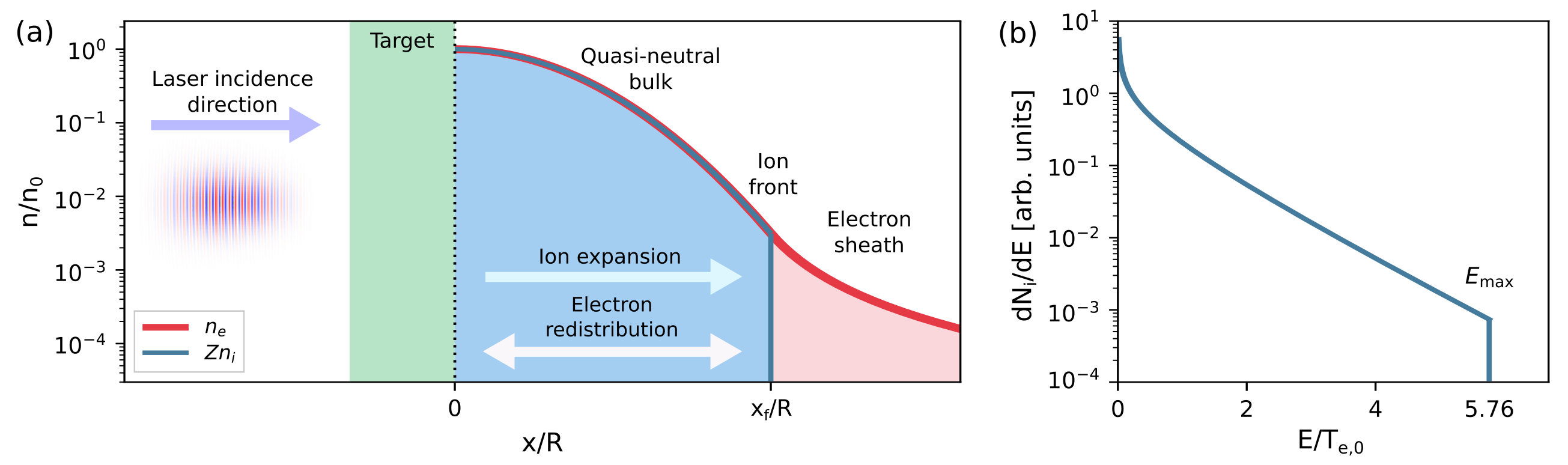}
    \caption{\textbf{Quasi-neutral plasma-expansion model and resulting ion spectrum.} \textbf{(a)} Schematic of the rear-side plasma expansion. The laser irradiates the target from the left, while the ions expand through the quasi-neutral bulk toward the ion front at $x_f/R$. Rapid electron-energy redistribution sustains an approximately uniform electron temperature in the bulk, whereas charge separation beyond the ion front forms the electron sheath. The electron density $n_e$ and charge-weighted ion density $Zn_i$ are shown in red and blue, respectively. \textbf{(b)} Ion-energy spectrum predicted by the adiabatic expansion model, $dN_i/dE \propto E^{-1/2}\exp(-E/T_{e,0})$, truncated at the predicted maximum proton energy $E_{\max}/T_{e,0}=W(m_p/m_e)\simeq5.76$.}
    \label{fig:mod_res}
\end{figure}

Our model develops around the self-similar one-dimensional expansion of a localized quasi-neutral plasma \cite{DorozhkinaSemenov1998, Kovalev2002, MurakamiBasko2006} (see Fig. \ref{fig:mod_res}). The plasma is initially composed of cold ions with charge $Ze$ and mass $m_i$, and an electron population with mass $m_e$, uniform initial temperature $T_{e,0}$ and initial number density $n_{e,0}$ at $x=0$. The expansion is assumed to be planar, collisionless, and isentropic, with negligible electron inertia. Electron heat transport is assumed to be sufficiently fast to maintain a spatially uniform temperature, $T_e(x,t)\simeq T_e(t)$, while the electron pressure $p_e=n_eT_e(t)$ follows the one-dimensional adiabatic law with polytropic index $\gamma=3$. In the quasi-neutral region, the densities of the species are $n_e\simeq Zn_i = n$. The electron pressure gradient generates an ambipolar electric field and drives the ion fluid. A self-similar solution of the continuity and momentum equations for electrons and ions is sought by introducing the variable $x/R(t)$, in which the spatial coordinate $x$ is normalized to the characteristic plasma size $R(t)$. The validity of the model assumptions, the detailed derivation, and the extension to plasmas with two electron-temperature populations are discussed in Methods Section~\ref{sec:Supp_model_details}. Here, we present the main results relevant to the comprehension of the present work. The characteristic plasma size and number density (in the long-time limit) are:
\begin{align}
    R(t) = \sqrt{R_0^2 + B\,c_{s,0}^2\,t^2} \sim \sqrt{B}\,c_{s,0}t, \qquad n(x,t)=\frac{n_{e,0}R_0}{\sqrt{B}\,c_{s,0}\,t}\exp{\left(-\frac{x^2}{2c^2_{s,0}t^2}\right)}, \label{eq:plasma_profile_model}
\end{align}
where $R_0$ is the plasma size at $t = 0$, $B$ is an integration constant and $c_{s,0}=\sqrt{ZT_{e,0}/m_i}$ is the initial ion-acoustic velocity, while the adiabatic law provides the evolution of the electron temperature as
\begin{equation}\label{eq:Ele_temp_trend}
    T_e(t)=T_{e,0}\left[\frac{R_0}{R(t)}\right]^2 \sim\, \frac{1}{t^2}.
\end{equation}
The initial electron internal energy is progressively
converted into directed ion motion while the electron population cools down adiabatically. The corresponding asymptotic ion-energy spectrum is
\begin{equation}\label{eq:spectrum_main}
    \frac{dN_i}{dE}\propto
    \frac{1}{\sqrt{EZT_{e,0}}}
    \exp{\left(-\frac{E}{ZT_{e,0}}\right)}.
\end{equation}
The characteristic ion spectral scale is set by $T_{e,0}$, as per the isothermal treatment \cite{mora2003plasma}; in the present case, however, $T_e(t)$ decreases during the expansion. The quadratic potential associated with the Gaussian quasi-neutral bulk matches the electron-only sheath described by Poisson's equation and a Boltzmann electron density relation, assuming the same instantaneous electron temperature in both regions. Using the asymptotic ion velocity field, valid in the late-time regime $R(t)\gg R_0$, this matching yields the following estimate for the maximum ion energy:
\begin{equation}\label{eq:emax_unclosed}
    E_{\max}(t)
    =ZT_{e,0}
    W\left[\frac{R^2(t)}
    {B\lambda_{D,e}^2(t)}\right],
\end{equation}
where $\lambda_{D,e}(t) = \sqrt{\epsilon_0\,T_e(t)/e^2\,n_0(t)}$ is the instantaneous electron Debye length, $n_0(t)=n_{e,0}R_0/R(t)$ is the electron density in $x=0$, $\epsilon_0$ is the vacuum permittivity and $e$ is the elementary charge. The same relation was obtained by Murakami and Basko \cite{MurakamiBasko2006} from a fully non-quasi-neutral self-similar solution for a finite plasma. For spherical geometry, they found $E_{i,\max}=2ZT_{e,0}W(\Lambda^2/2)$, where
$\Lambda=R/\lambda_{D,e}$ is constrained to remain constant, yielding a finite maximum ion energy. Conversely, in the present one-dimensional adiabatic solution $R/\lambda_{D,e}$ varies in time, and the dimensionless argument of the Lambert $W$ function scales as $t^3$ at late times. Consequently, albeit the bulk electron population cools and the accelerating field progressively weakens, the present self-similar fluid solution does not by itself select a finite maximum ion energy. A dynamic criterion determining when this description ceases to sustain further effective acceleration is thence required and will be introduced in the subsequent Section.

\subsection{Analytical dynamic closure for quasi-neutral expansion} \label{sec:Model_Closure}
Eq. \ref{eq:emax_unclosed} connects the maximum ion energy at the expansion front to the evolution of the quasi-neutral bulk plasma. As widely discussed in the following, the quantities $R(t)$ and $\lambda_{D,e}(t)$ can be related to two characteristic times associated with the electron and ion motion, respectively. Although these characteristic times are introduced independently of the self-similar expansion model, they describe the general physical timescales associated with electron-energy redistribution and ion response. Their comparison can therefore identify when the assumptions underlying the quasi-neutral adiabatic solution cease to hold. In a collisionless plasma, the electron travel time across the plasma is related to the heat transport across the whole plasma itself and, thus, to the capacity of the electron fluid to relax toward a uniform temperature in space. This time can be expressed as
\begin{equation}
\label{tau_e}
    \tau_e(t) := \frac{\sqrt{2}\,R(t)}{\sqrt{B}\,v_{e,\mathrm{th}}}=\frac{\sqrt{m_e}\,R(t)}{\sqrt{B\,T_e(t)}}\;,
\end{equation}
where the plasma length scale is chosen to be the $1/e$ half-width of the Gaussian density profile, and 
\begin{equation}
\label{eq:ele_thermal_vel}
v_{e,\mathrm{th}}(t) = \sqrt{2\,T_{e}(t)/m_e}
\end{equation}
is the characteristic electron thermal velocity. The characteristic ion response time to a charge-density perturbation in the bulk (i.e., the inverse ion plasma frequency) is
\begin{equation}
\label{tau_i}
    \tau_i(t) := \frac{\lambda_{D,e}(t)}{c_s(t)}=\frac{\lambda_{D,e}(t)\sqrt{m_i}}{\sqrt{ZT_e(t)}}\;,
\end{equation}
being $c_s(t) = \sqrt{ZT_{e}(t)/m_i}$ the ion acoustic velocity. When $\tau_i(t)\gg\tau_e(t)$, the electron response to the local motion of the ions, and thus to the rarefaction, can be deemed instantaneous, and the acceleration takes place at a uniform temperature. This condition on the characteristic times is equivalent to Eq. \ref{eq:heat_flux} in the Methods Section \ref{sec:Supp_model_details} and was proposed by Mora et al. \cite{MoraPellat1979}. Moreover, the electrostatic-like potential relaxes immediately with the bulk evolution under this assumption. While the plasma expands and the electron temperature decreases, $\tau_e(t)$ approaches $\tau_i(t)$, and the electron population cannot relax instantaneously with respect to the rarefaction of the ion fluid driven by the charge separation. Thence, owing to this reduced heat transport, the accelerating field for the ions cannot be effectively described by the sheath generated by a uniform temperature, and the response progressively becomes more local. 
As this transition is approached, the time evolution of \(R(t)/\lambda_{D,e}(t)\) is expected to deviate from that predicted by the ambipolar adiabatic model. Nevertheless, Eq.~\ref{eq:emax_unclosed}, which relates the bulk-plasma properties to the ion-front position, is expected to remain valid up to \(\tau_i(t)\approx\tau_e(t)\) for the following reasons: 
\begin{enumerate}
    \item  Deviations from the Gaussian profile are not expected to take place on the time scale of the ion acceleration, as also verified with kinetic simulations (see Section \ref{sec:PIC_comparison}).
    \item The Lambert function in Eq. \ref{eq:emax_unclosed} has a weak dependence on the argument. Thus, the deviation of the predicted $R(t) / \lambda_{D,e}(t)$ in time for the bulk has a mild effect on the temporal evolution of the front position.
    \item The validity of Eq. \ref{eq:emax_unclosed} in other expansion regimes (i.e., different geometries and non-adiabatic) has been already verified by \textit{Murakami et al.} \cite{Murakami2005LimitedMass, MurakamiBasko2006}.
    \end{enumerate}
As the condition $\tau_i(t) = \tau_e(t)$ is progressively approached, the ambipolar model becomes increasingly unable to accurately describe the fluid evolution of the bulk plasma, since the ion response timescale becomes comparable to—and may eventually become shorter than—the timescale over which the electron population relaxes toward a uniform temperature. In this case, a more appropriate description of the fluid motion should consider the electron energy transport and the variation of temperature across the plasma length. This transition toward a heat-transfer-limited regime is consistent with polytropic fluid models, in which the front kinetic energy approaches a finite asymptotic value determined by the polytropic index and the initial specific fluid energy, $E_{\max}=\gamma/(\gamma-1)\,T_{e,0}$, upon identifying the latter with the initial electron temperature \cite{Tzuk1993}. Introducing the dynamic closure $\tau_i(t) = \tau_e(t)$, Eq. \ref{tau_e} and Eq. \ref{tau_i}, one can compute $R(t) / \lambda_{D,e}(t)$ for which the expansion migrates to a heat-transfer-limited, polytropic-like expansion:
\begin{equation}
\frac{R(t)}{\lambda_{D,e}(t)}=\sqrt{\frac{B\,m_i}{Zm_e}}\;.
\end{equation}
Consistently with the assumptions on the validity of Eq. \ref{eq:emax_unclosed}, this result can be utilized to compute the maximum ion energy in continuity with the transition to the polytropic expansion, obtaining a closure for $E_{\max}$ as
\begin{equation}\label{eq:W_func}
    E_{\max} = Z\,T_{e,0}\,W\biggl(\frac{R^2(t)}{B\,\lambda^2_{D,e}(t)}\biggr) =  Z\,T_{e,0}\, W\biggl(\frac{m_i} {Z\,m_e}\biggr)\;.
\end{equation}

The timescale condition leading to Eq.~\ref{eq:W_func} describes the loss of electron--ion scale separation from the perspective of the quasi-neutral bulk. The same transition can be interpreted locally at the plasma--vacuum interface by adopting a quasi-static description of the plasma--vacuum interface \cite{PassoniLontano2004}. The electron population is assumed in instantaneous equilibrium with the slowly evolving ion population, while the energetic reservoir available to sustain the sheath is referred to the electron distribution at the onset of the expansion. Thence, we describe the population feeding the sheath through the reference density $n_{e,0}$ and an exponential initial energy distribution characterized by the temperature $T_{e,0}$. The magnitude of the electrostatic potential drop between the quasi-neutral plasma bulk and the ion front is $\Phi_{\max}\equiv\phi_{\mathrm{bulk}}-\phi_{\mathrm{front}}>0$. The sheath acts as an energy barrier: ions crossing this potential drop acquire the energy $E_{\max}=Ze\Phi_{\max}$, whereas only electrons whose initial kinetic energy $E$ exceeds $e\Phi_{\max}$ can overcome the potential barrier and retain the residual kinetic energy $E-e\Phi_{\max}$. Integrating this residual energy over the portion of the electron distribution
\begin{equation}
    p_0(E) = \frac{1}{T_{e,0}}\exp{\left(-\frac{E}{T_{e,0}}\right)} \label{eq:initial_electron_distribution}
\end{equation}
above the barrier provides the local energy-density scale $u_{e,res}$ still available to support charge separation and further advance of the sheath relative to the ion front:
\begin{equation}\label{eq:residual_energy_density}
    u_{e,\mathrm{res}} =  n_{e,0} \int_{e\Phi_{\max}}^\infty \left(E-e\Phi_{\max}\right) p_0(E)\,dE = n_{e,0}T_{e,0}\exp{\left(-\frac{E_{\max}}{Z T_{e,0}}\right)}.
\end{equation}
We associate this residual electron energy density of the electrons with an effective transport velocity $v_{e,\mathrm{eff}}$ defined by
\begin{equation} \label{eq:electron_drift_energy_density}
    u_{e,\mathrm{res}} = \frac{1}{2}n_{e,0}m_e v_{e,\mathrm{eff}}^2.
\end{equation}
By considering the characteristic electron thermal velocity (see Eq. \ref{eq:ele_thermal_vel}) at the onset of the expansion $v_{e,\mathrm{th},0}= \sqrt{2\,T_{e,0}/m_e}$ and substituting Eq. \ref{eq:electron_drift_energy_density} in Eq. \ref{eq:residual_energy_density}, we obtain
\begin{equation} \label{eq:vel_eff}
    v_{e,\mathrm{eff}} = v_{e,\mathrm{th},0}\,\exp{\left(-\frac{E_{\max}}{2Z T_{e,0}}\right)}.
\end{equation}
Accordingly, for a higher potential barrier, faster electrons are selected from the tail of the distribution, reducing the residual kinetic-energy content of the population able to propagate beyond the ion front. For the ions, their maximum velocity $v_{i,\mathrm{max}}= \sqrt{2\,E_{\mathrm{max}}/m_i}$ can be expressed as a function of the ion acoustic velocity at the onset of the expansion $c_{s,0}=\sqrt{ZT_{e,0}/m_i}$ as
\begin{equation} \label{eq:vel_ions}
    v_{i,\mathrm{max}} = \sqrt{\frac{2E_\mathrm{max}}{ZT_{e,0}}}c_{s,0}.
\end{equation}
Saturation is approached when the effective transport velocity of the electrons able to overcome the barrier becomes comparable to the maximum ion velocity, so that further electron--ion separation is suppressed, and the additional work performed by the sheath field on the highest-energy ions becomes progressively negligible, i.e.,
\begin{equation} \label{eq:vel_closure_quasistatic}
     v_{e,\mathrm{eff}} \approx v_{i,\mathrm{max}}.
\end{equation}
Substituting Eqs. \ref{eq:vel_eff} and \ref{eq:vel_ions} into Eq. \ref{eq:vel_closure_quasistatic} and using the definitions of \(v_{e,\mathrm{th},0}\) and \(c_{s,0}\) recovers the same relation as Eq. \ref{eq:W_func}. Therefore, while the adiabatic model identifies saturation through the loss of electron--ion timescale separation in the bulk, the quasi-static picture provides the corresponding local interpretation at the plasma--vacuum interface, where the electron population capable of sustaining the sheath can no longer significantly outrun the ion front.

\section{Model validation through PIC simulations and literature experimental data} \label{sec:PIC_comparison}
We now apply the model and dynamical closure described in the previous Section to TNSA. 
Although multiple ion species are usually accelerated, we restricted our analysis to protons since they rapidly outrun the heavier ions and form the leading edge of the plasma expansion. An extensive campaign of multidimensional TNSA PIC simulations is performed using the SMILEI PIC code~\cite{derouillat2018smilei}. The target is made of fully-ionized Al ions with density equal to 100 $n_c$ and 50 $n_c$ in 1-2D and 3D simulations, respectively, while the contaminant thickness and density are kept equal to 0.1 µm and 10 $n_c$, respectively. Here $n_c\,=\,\epsilon_0 m_e \omega^2/e^2 $ is the critical density, where $\omega$ is the laser pulse frequency. The influence of the contaminant density on the plasma expansion in TNSA is also investigated in the Methods Section \ref{sec:cont_influence} through dedicated PIC simulations. The laser has normal incidence and Gaussian spatial and temporal profiles, an intensity spatial FWHM of 2.8 µm in 2D and 3D simulations, and a wavelength of 0.8 µm. Additional details about PIC simulations are provided in Section \ref{Sec:supp_PIC}.

\subsection{Plasma density and electron temperature evolution}
We first focus on the results of a representative 2D simulation ($\tau_{I} =$ 30 fs and $d_{t} =$ 3 µm and $\mathrm{H^{+}}$ contaminants) and perform a systematic comparison with the adiabatic expansion model predictions detailed in Section~\ref{sec:Adiabatic_Model}. The results obtained from the different parameter scans are presented in Section \ref{sec:PIC_scan_E_max}.

\begin{figure}[!t]
    \centering
    \includegraphics[width=0.95\textwidth]{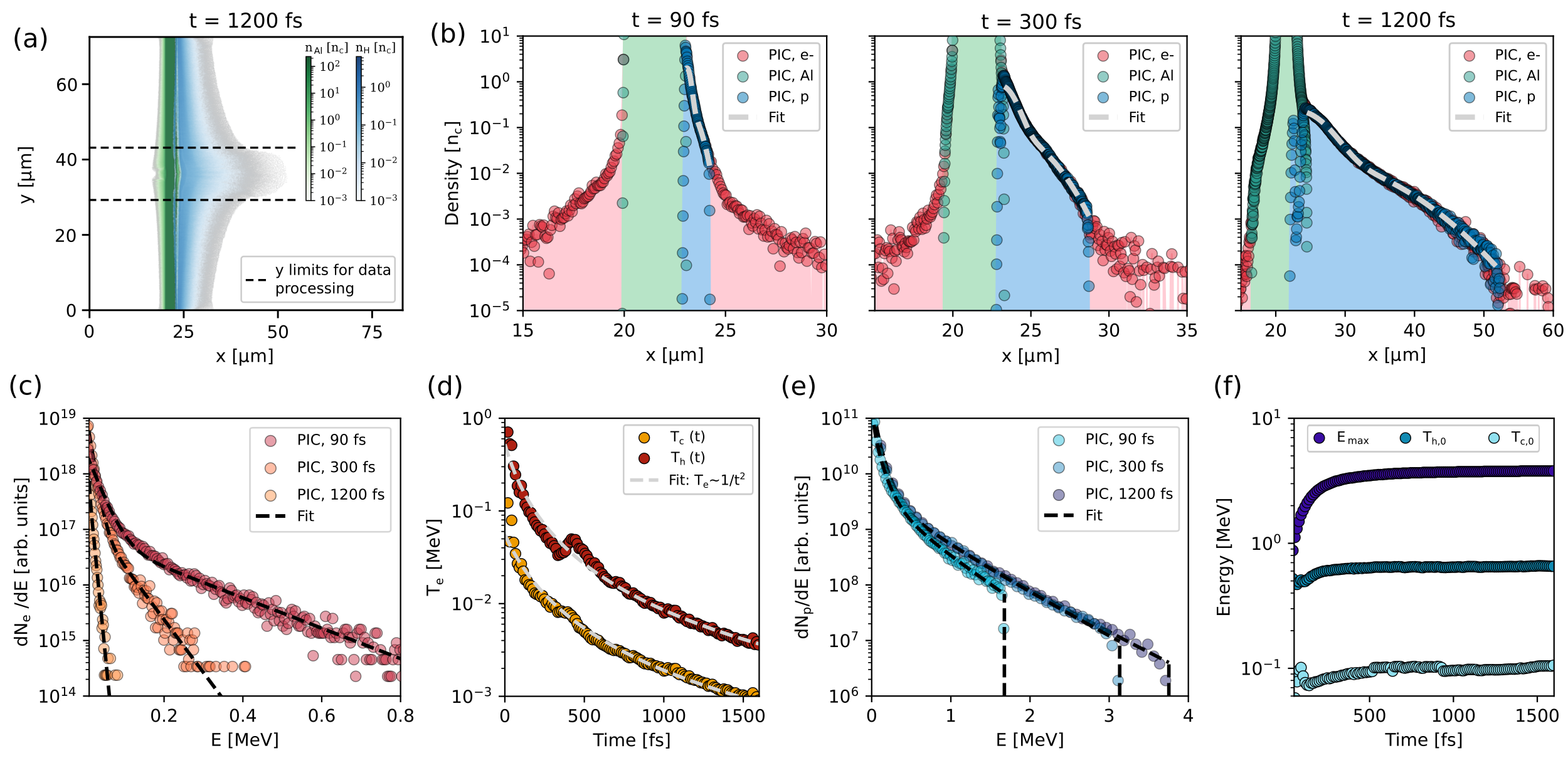}
    \caption{\textbf{Representative 2D PIC simulation results}. \textbf{(a)} Al and H ion density map at 1200 fs after laser interaction with the target. Dotted lines bound the region selected to average the density profiles and energy spectra. \textbf{(b)} Average electron (red), Al ion (green), and proton (blue) density profiles at 90, 300, and 1200 fs. The dashed gray line is the two-population Gaussian fit (Eq. \ref{eq:twoT_ion_density_final} of the Methods Section \ref{sec:two_temperature_model}). \textbf{(c)} Electron spectra (color markers) and two-temperature exponential fits (dashed black lines). \textbf{(d)} Fitted electron temperature trends as a function of time. $T_{e} \sim 1/t^2$ fits are superimposed. \textbf{(e)} Proton spectra (color markers) and two-temperature fits (dashed black lines) with Eq. \ref{eq:twoT_spectrum} of the Methods Section \ref{sec:two_temperature_model}. \textbf{(f)} Maximum proton energy and fitted temperature trends as a function of time.}
    \label{fig:2D_sim_res}
\end{figure}

The density profiles are averaged over a transverse interval of width $8w_0$ (with $w_0 = 1.68$ µm being the laser waist) along the $y$-direction, centered at the simulation box midpoint. This averaging region is indicated by the dashed lines in Fig. \ref{fig:2D_sim_res}(a), superimposed on a density map of the target and contaminant protons obtained 1200 fs after the laser-target interaction time. The density profiles are shown in Fig. \ref{fig:2D_sim_res}(b) at three different timesteps following the laser impact, defined as the instant when the energy transferred to the plasma reaches half of its final value. Protons are accelerated by the charge-separation field generated as the electrons expand beyond the rear surface of the contaminant layer. Density profiles are accurately reproduced by superposition of two Gaussian components of the form given in Eq. \ref{eq:plasma_profile_model}. Fitting the profiles at the end of the simulation gives characteristic initial electron temperatures $T_{h,0}=0.57$~MeV and $T_{c,0}=0.08$~MeV. The hotter component is associated with laser-generated fast electrons, whereas the colder component corresponds to the denser background-electron population, which is heated indirectly by the fast-electron current \cite{passoni2004charge, antici2008hot}. Note that the model results presented in previous Sections obtained for a single-temperature plasma can also be extended to a two-temperature expansion \cite{MurakamiBasko2006} as detailed in the Methods Section \ref{sec:two_temperature_model}. 

The electron energy spectra are obtained by applying the same spatial filter along the $y$-direction as that adopted for the density profiles and considering only the region located beyond the initial rear surface of the target (i.e., $x > 23.1$ $\mathrm{\mu m}$). Three spectra are shown in Fig. \ref{fig:2D_sim_res}(c), corresponding to the same times considered for the displayed density profiles. The spectra reveal the presence of cold and hot electron populations being well described by the superposition of two exponential distributions, as shown by the black dashed lines. The temporal evolution of the cold ($T_c$) and hot ($T_h$) electron temperatures, shown in Fig. \ref{fig:2D_sim_res}(d), exhibits a $\sim t^{-2}$ decay, in agreement with the adiabatic model.
The initial values, $T_{h,0}=0.53$~MeV and $T_{c,0}=0.06$~MeV from the fitted trends, are consistent with those extracted from the density-profile fits. The transient temperature increase observed at $t\approx 400~\mathrm{fs}$ is attributed to a surface return current, whereby electrons from the target periphery are redirected towards its center. This phenomenon is temporally localized, after which the electron temperatures resume their monotonic decrease of $\sim 1/t^2$ as predicted by Eq. \ref{eq:Ele_temp_trend}.
The proton energy spectra at the three selected times are shown in Fig. \ref{fig:2D_sim_res}(e). The spectra are fitted using the superposition of two components described by Eq. \ref{eq:spectrum_main}, demonstrating that the adiabatic model accurately reproduces the shape of the proton spectrum. The temporal evolution of the temperatures retrieved from the fit of the proton spectra and of the maximum proton energy are shown in Fig. \ref{fig:2D_sim_res}(f). During the first $\sim 500~\mathrm{fs}$ following the laser--target interaction, the protons at the expansion front acquire more than  90 \% of their final energy. Over the same timescale, the fitted $T_{h,0}$ and $T_{c,0}$ converge towards the values obtained from the density profile and associated with the electron spectra at the onset of the expansion. This analysis allowed us to conclude that the one-dimensional adiabatic model can effectively describe the expansion of the TNSA plasma, accounting for the cooling of the electron population as its energy is transferred to the contaminant-ion population. 

\subsection{Assessment of the solution breakdown conditions}
\begin{figure}[!t]
    \centering
    \includegraphics[width=0.95\textwidth]{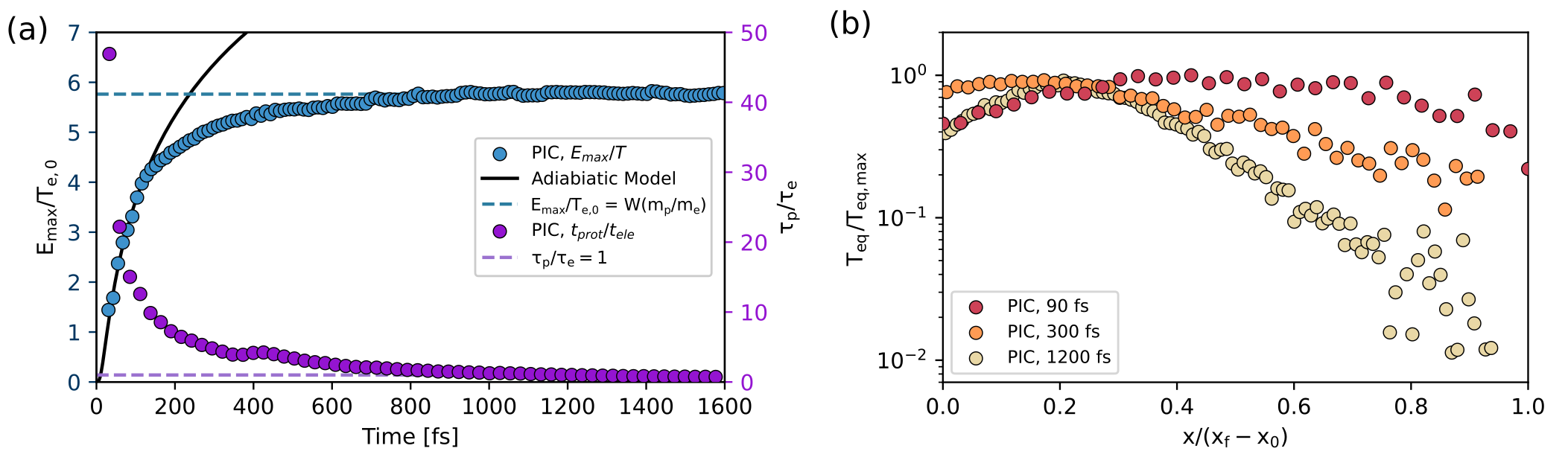}
    \caption{\textbf{Evolution of the maximum proton energy over temperature ratio and electron temperature profile through the plasma.} \textbf{(a)} Ratio between maximum proton energy and hot electron temperature retrieved by the fit of the PIC proton spectra (blue markers), predicted by Eq. \ref{eq:emax_unclosed} (black line) and the asymptotic value from Eq. \ref{eq:W_func} (blue dashed line). Ratio $\tau_{p} / \tau_{e}$ from the PIC simulation (purple markers). The breakdown condition $\tau_{p} = \tau_{e}$ is reported as a purple dashed line. \textbf{(b)} Normalised electron temperature profiles of the expanding plasma at different timesteps. In red, the normalised spatial profile after 90 fs, in orange after 300 fs and in yellow after 1.2 ps from the laser interaction with the target.}
    \label{fig:Break_cond}
\end{figure}

To confirm the breakdown condition for the quasi-neutral adiabatic model based on the considerations of the electron heat transport, the prediction for the temporal evolution of $E_{\max}/ZT_{e,0}$ from Eq. \ref{eq:emax_unclosed} is compared to the results from PIC simulation in Fig. \ref{fig:Break_cond}(a). We consider only the role played by the hot electron population in determining the ion maximum energy, i.e., $T_{e,0} \equiv T_{h,0}$, since $T_{h,0}$ is more than 6 times higher with respect to  $T_{c,0}$. Indeed, the contribution of the cold electron population can be neglected, as its contribution to the maximum proton energy is minor (see Methods Section \ref{sec:two_temperature_model}).
One can observe Eq. \ref{eq:emax_unclosed} becomes progressively less accurate while the plasma evolves. By inspecting the same figure for the evolution of the estimated $\tau_p/\tau_e$ from Eq.s \ref{tau_e} and \ref{tau_i} and exploiting the fitted $T_h(t)$, $R(t)$ and $\lambda_{D,e}(t)$ from the PIC simulation, we notice that the same progressive loss in accuracy is accompanied by the reduction of $\tau_p/\tau_e$. Moreover, when the ratio approaches unity (i.e., $\tau_p\simeq\tau_e$), the $E_{\max}/ZT_{e,0}$ from the simulation bends up to the asymptotic value $E_{\max}/T_{e,0} = W(m_p/m_e) \approx 5.76$ (dashed horizontal blue line) predicted by Eq. \ref{eq:W_func} for protons.

The slow and progressive deviation from the uniform temperature of the adiabatic model towards an asymptotic behavior can be interpreted as the progressive loss of validity of the hypothesis of temperature uniformity and the evolution towards a heat-transfer-limited expansion, in which $\gamma$ evolves up to an asymptotic value that depends on the plasma evolution. To test this physical interpretation, we reconstructed the local electron-temperature profile directly from the electron distribution function in the PIC simulation after removing the collective fluid motion associated with the quasi-neutral plasma expansion. We filtered the electron population by considering only electrons located behind the initial target rear side and within a transverse interval of width $8w_0$, as shown in Fig. \ref{fig:2D_sim_res}(a). It is the local pressure-equivalent temperature $T_{\mathrm{eq}}(x)$ of the complete electron distribution, corresponding to the density-weighted average of \(T_{h}\) and \(T_{c}\) when the two populations share the same collective velocity. Details about the calculation of $T_{\mathrm{eq}}(x)$ from the PIC are provided in the Methods Section~\ref{sec_supp:PIC_temp_calc}.

The transversely averaged longitudinal profiles of $T_{\mathrm{eq}}(x)$ normalized over their maxima $T_{\mathrm{eq, max}}$ for the $\tau_p\gg\tau_e$, $\tau_p \gtrsim \tau_e$ and asymptotic regimes are presented in Fig. \ref{fig:Break_cond}(b). In the spatial coordinate, the profiles are re-centered on the fitted center of the Gaussian expansion profile (i.e., $x \approx 23.1$ $\mathrm{\mu m}$) and re-normalized to the front position. While when $\tau_p\gg\tau_e$ the temperature profile is almost flat, when $\tau_p$ approaches $\tau_e$ the most external part of the plasma starts to cool down more rapidly than the plasma bulk. When reaching the asymptotic regime, the cooling of the plasma far from the center is evident, showing a difference of almost two orders of magnitude with respect to the plasma bulk. The loss of validity of the uniform temperature model and the evolution towards the heat-transfer-limited expansion are, thence, clear for $\tau_p\simeq\tau_e$, supporting the hypothesis on the adiabatic model breakdown condition leading to Eq. \ref{eq:W_func}.

\subsection{Validation of the maximum proton energy prediction against PIC simulations}\label{sec:PIC_scan_E_max}
The general validity of Eq. \ref{eq:W_func} for the maximum proton energy in TNSA is assessed through diverse PIC simulations (see the Methods Section \ref{Sec:supp_PIC} for the complete list of parameters). We consider the values of $E_{\max}$ and $T_{e,0}$ (being $T_{e,0} \equiv T_{h,0}$ the high-temperature component) extracted from the fit of the proton spectra at the end of the simulations (see Fig. \ref{fig:PIC_spectra_end} of the Methods Section \ref{Sec:supp_PIC}). 

\begin{figure}[!t]
    \centering
    \includegraphics[width=0.95\textwidth]{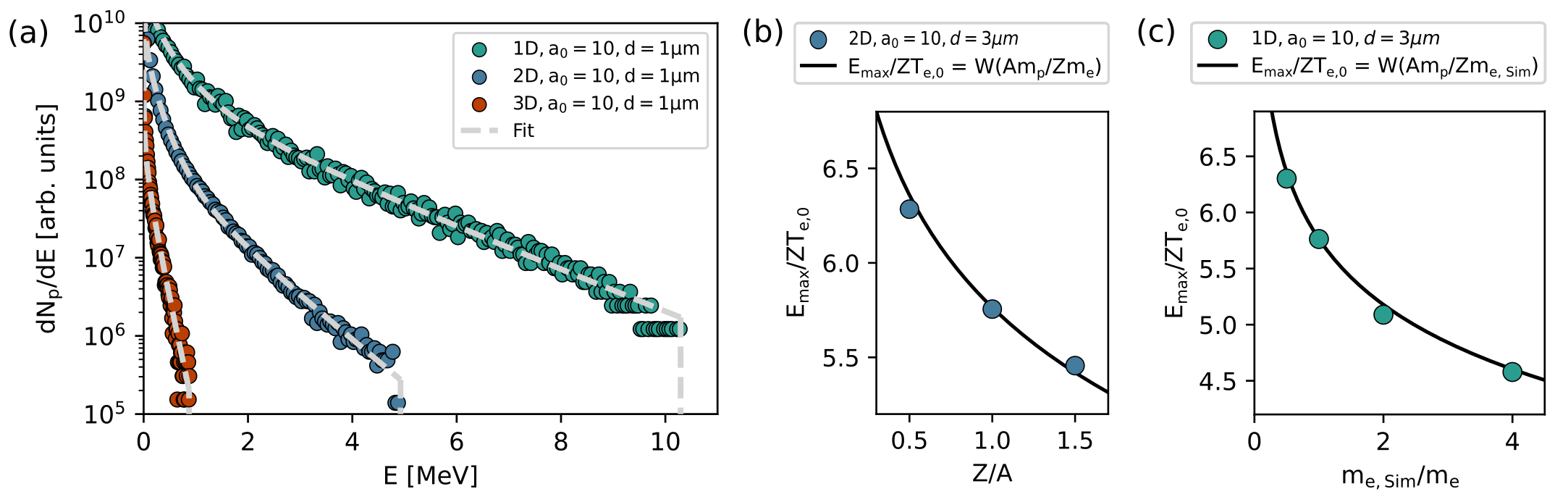}
    \caption{\textbf{Comparison between model and PIC results varying the dimensionality and mass-over-charge ratio}. \textbf{(a)} Proton energy spectra obtained from 1D (green), 2D (blue), and 3D (red) PIC simulations for $a_0=10$ and a $1~\mu\mathrm{m}$-thick target. Dashed grey lines are the two-temperature spectrum fit (Eq. \ref{eq:twoT_spectrum} of the Methods Section \ref{sec:two_temperature_model}). Ratio $E_{\max}/ZT_{e,0}$ as a function of \textbf{(b)} the ion $Z/A$ ratio from 2D simulations and \textbf{(c)} the simulated-to-physical electron-mass ratio $m_{e,\mathrm{Sim}}/m_e$ from 1D simulations. Black lines are obtained from Eq. \ref{eq:W_func}.}
    \label{fig:Scan_PIC_sim_1}
\end{figure}

Fig. \ref{fig:Scan_PIC_sim_1}(a) shows three proton spectra obtained from 1D, 2D, and 3D PIC simulations of a laser pulse with $a_0=10$ and a FWHM duration of $\tau_I =30~\mathrm{fs}$ interacting with the same target
. The effect of dimensionality on the maximum proton energy is evident: from 1D to 3D, $E_{\mathrm{max}}$ decreases by approximately one order of magnitude. Nevertheless, the spectra retain the shape predicted by the adiabatic-expansion model (see Eq. \ref{eq:spectrum_main}), as demonstrated by the fits superimposed on the PIC results. Since Eq. \ref{eq:W_func} predicts that the ratio $E_{\max}/T_{e,0}$ has a dependence on the ion-to-electron charge-to-mass $Z/A$ ratio, the scaling is tested by varying the contaminant $Z/A$ ratio in 2D PIC simulations ($\mathrm{H^{+}}$, $H^{1.5+}$ and $He^{2+}$ contaminant species) and the electron mass in 1D PIC simulations ($m_{e,Sim} = m_{e}$, $0.5m_e$, $2m_e$ and $4m_e$ simulated electron mass). 
The ratios obtained from the simulations are compared with the analytical trends described by $E_{\max}/ZT_{e,0} = W(A m_p/(Z m_e))$ in Fig. \ref{fig:Scan_PIC_sim_1}(b,c). In both scans, the simulation results agree well with the analytical prediction, confirming the expected dependence on the ion mass-to-charge ratio and the electron mass.

\begin{figure}[!h]
    \centering
    \includegraphics[width=0.95\textwidth]{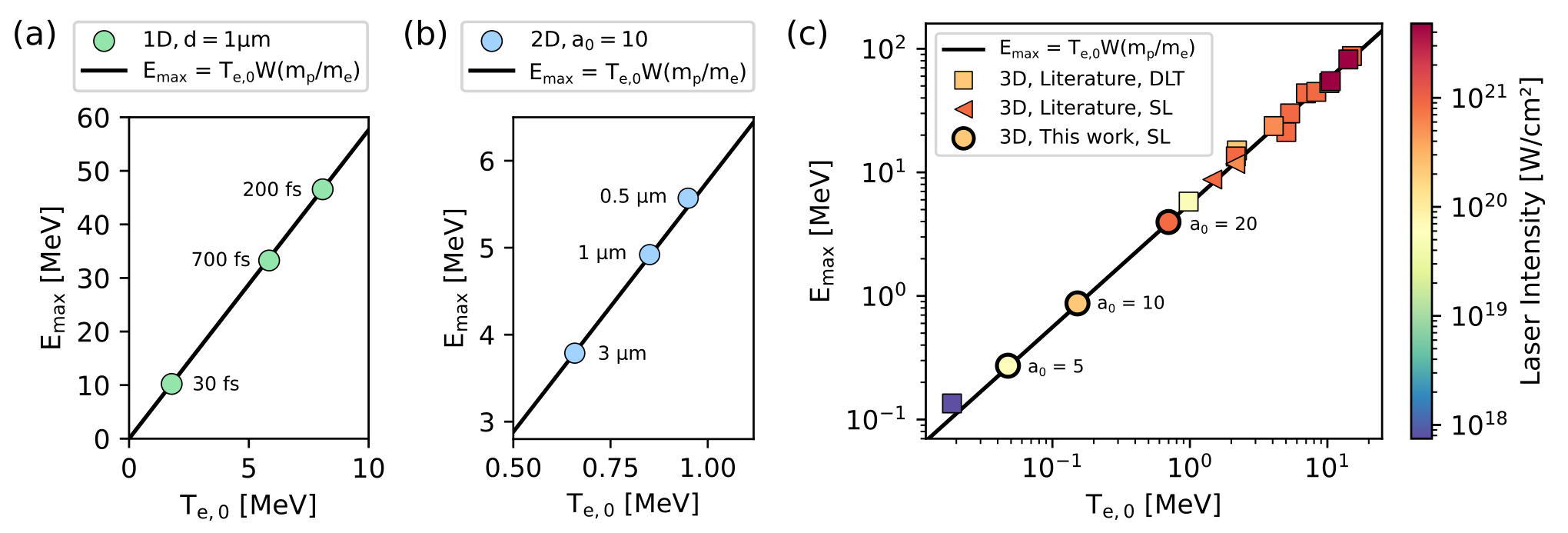}
    \caption{\textbf{Comparison between model and PIC results varying the laser and target parameters}. 
    $E_{\max}$ as a function of $T_{e,0}$ for \textbf{(a)} 1D simulations with different laser-pulse durations at constant laser energy, \textbf{(b)} 2D simulations with different target thicknesses and \textbf{(c)} 3D simulations performed in this work (circles) and 3D PIC simulation results from literature \cite{maffini2023towards, maffini2026nanofoam, formenti2024three, formenti2022modeling, passoni2019superintense, maffini2023laser, galbiati2025numerical}. The marker colour indicates the laser intensity. Black lines are obtained from Eq. \ref{eq:W_func}.}
    \label{fig:Scan_PIC_sim_2}
\end{figure}

The effect of the laser-pulse duration is studied through a set of 1D PIC simulations 
in which the time intensity FWHM is varied from $30$ to $700~\mathrm{fs}$ while keeping the laser energy constant and adjusting the intensity accordingly. 
The proton spectrum for the $30~\mathrm{fs}$ case is shown in green in Fig. \ref{fig:Scan_PIC_sim_1}(a), whereas the values of $E_{\max}$ and $T_{e,0}$ are presented in Fig. \ref{fig:Scan_PIC_sim_2}(a). Overall, the numerical results are in agreement with the linear scaling $E_{\max} \approx 5.76\,T_{e,0}$ from Eq. \ref{eq:W_func}. 
In addition, the effect of target thickness is investigated using three 2D PIC simulations 
with Al foil thicknesses of $0.5$, $1.0$, and $3.0\,$µm. The $3.0~\mu\mathrm{m}$ case was discussed in detail in the previous Sections, while the proton spectrum obtained for the $1.0~\mu\mathrm{m}$ target is shown in blue in Fig. \ref{fig:Scan_PIC_sim_1}(a). The values of $E_{\max}$ and $T_{e,0}$ are reported in Fig. \ref{fig:Scan_PIC_sim_2}(b).

Further validation is performed using 3D PIC simulations with normalized laser intensities $a_0=5$, $10$, and $20$, all with targets of thickness $1.0\,$µm and $\tau_I =30~\mathrm{fs}$. The proton spectrum corresponding to $a_0=10$ is reported in red in Fig. \ref{fig:Scan_PIC_sim_1}(a). As shown in Fig. \ref{fig:Scan_PIC_sim_2}(c), the resulting values of $E_{\max}$ and $T_{e,0}$ also lie along the trend predicted by Eq. \ref{eq:W_func}. These new results, reported as circular markers, are complemented by values extracted from 3D PIC proton spectra reported in the literature \cite{maffini2023towards, maffini2026nanofoam, formenti2024three, formenti2022modeling, passoni2019superintense, maffini2023laser, galbiati2025numerical}. Most of these studies considered not only different laser intensities but also double-layer targets consisting of a solid substrate coated with either a homogeneous or nanostructured low-average-density layer designed to enhance laser absorption and TNSA performance. Despite the wide range of laser and target configurations, these literature data, reported as square markers, follow the same predicted trend, further corroborating that the proposed relation is independent of the target configuration.

\subsection{Comparison between the dynamic closure and TNSA literature experimental data}\label{sec:Literature_scan_E_max}
\begin{figure}[t!]
    \centering
    \includegraphics[width=0.9\textwidth]{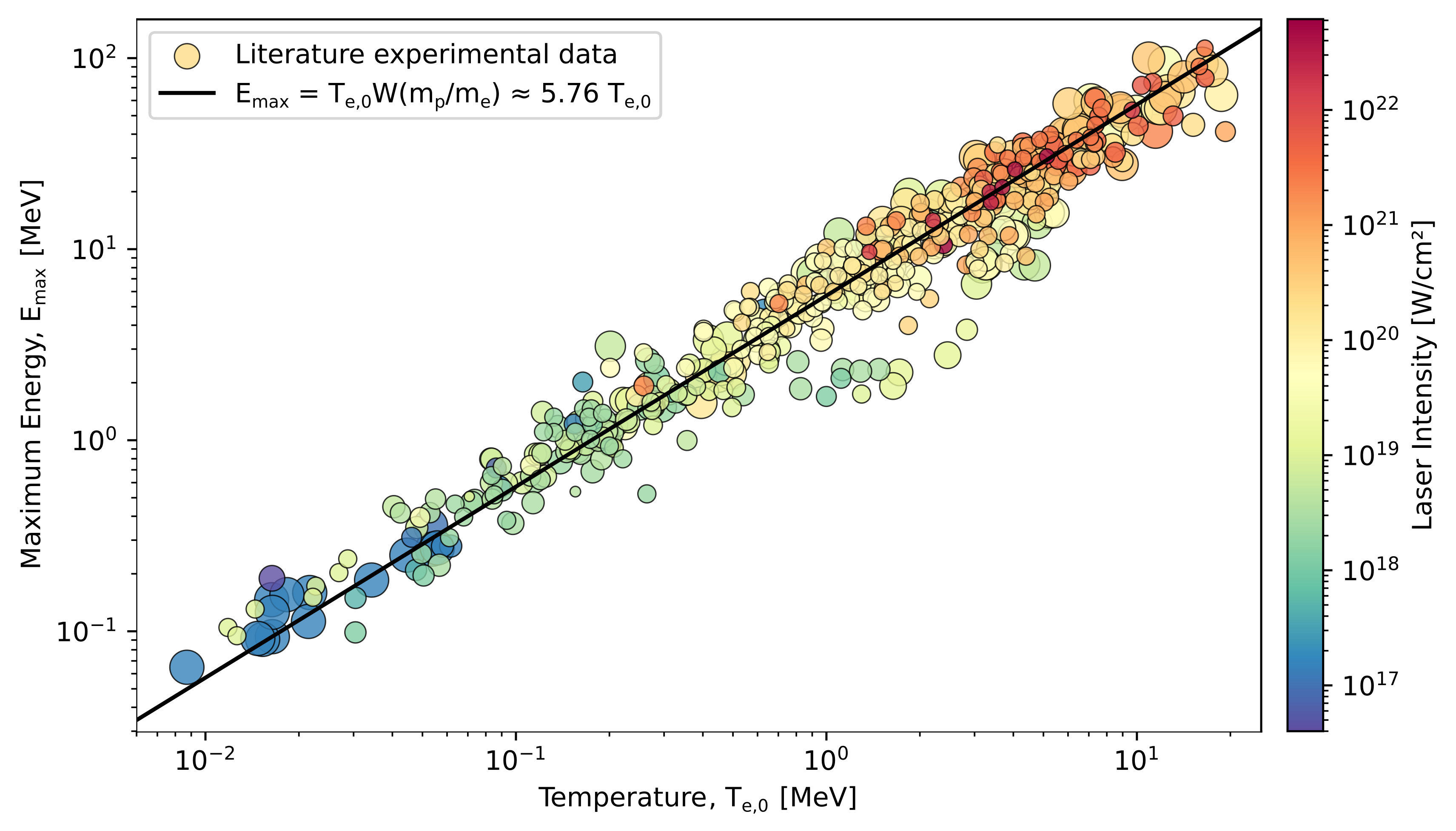}
    \caption{\textbf{Analysis of experimental proton spectrum data from the literature}. Comparison between the maximum proton energies and initial electron temperatures obtained by fitting experimental spectra with Eq. \ref{eq:spectrum_main} (markers) and predicted by Eq. \ref{eq:W_func} (black line). The marker size is proportional to the logarithm of the laser pulse duration and the color is associated with the laser intensity.}
    \label{fig:Liter_rev}
\end{figure}

An extensive literature review is conducted on studies concerning TNSA. A total of 530 proton spectra, obtained under different experimental conditions and reported in 180 articles \cite{Osvay2026, Dover_2020, Schollmeier2007, prasad2011proton, NOAMANULHAQ2018191, Hornung2020, Filippov2026, Brenner_2011, Baccou_2015, Gopal_2016, Sedov2019, Schwoerer2006, kar2016guided, dover2023enhanced, Higginson2018, MillnCallado2026, kroll2022tumour, obst2017efficient, Khaghani2017, Antici_2017, Kaymak_2019, brack2020spectral, vallieres2021enhanced, gizzi2021enhanced, Wilson_2022, singh2022low, Pe_as_2024, Tochitsky_2025, Wang2025, Dalui2014, Dalui_2015, Lbcke2017, Murakami_2001, McKenna_2002, fritzler2003proton, Kishimura2004, Oishi_2005, Fukumi_2005, neely2006enhanced, Fuchs2007_PoP_2, Yogo2007, Flippo2008, Nishiuchi2008, Flippo2008_RevSciInst, Lee_2009, Hou_2009, Gaillard_2011, Choi2011, Morrison20123695061, Dollar2013, green2014high, Su2014, dover2017scintillator, Ferri2018, Batani2018, Afshari2020, Ebert2020, Geng2020, Martinez2021, Schmitz2022, L_cz_2022, Kojima2023, Gonzalez_Izquierdo2024, Huault2024PoP, Cernaianu2025, Scisci__2025, Yao_2025, Lacoste_2025, Smith2026, Eftekhari_Zadeh2026, OKIHARA2002, geng2018generating, Kanasaki2016ThePE, fang2016different, Lu_2015, Tata_2024, Kraft_2018, Sommer_2018, Tayyab_2019, McIlvenny2020, Krishnamurthy_2023, Burza2011, poole2018laser, Morrison_2018, prencipe2021efficient, Tan_Zhi_Xin_2010, Snchez2018, Seimetz_2016, Bellido_2017, Spencer2003ExperimentalSO, McKenna2004PhysRevE, Yogo2008, Willingale2009, dollar2012finite, PhysRevLett_116_205002, Snavely2000, kaluza2004influence, Fuchs2007_PoP, McKenna2005084801, Gizzi2020PhysRevRe, PhysRevResearch_7_023190, NoamanulHaq2017, Yan_2024, Salvadori_2024, Lee_2008, Tayyab_2014, Markey_2010, G_de_2017, Maksimchuk_2000, Matsukado_2003, Keppler_2022, Hoffmeister_2013, Margarone_2015, Mirani2025, bhutwala2020development, Maksimchuk2004, TerAvetisyan2006, Borghesi_2006, jiang2023generation, Ogura2012, CULFA_2017, Yao2024EnhancedEC, Cohen2026, Jiao2026, Liao2018, xu2019detection, hey2008use, foord2007mev, sciscio2014bidimensional, soloviev2017experimental, mackinnon2002enhancement, masood2014compact, qin2022high, allen2004direct, volpe2019generation, bayart2019fast, li2023introduction, liu2024synergistic, shou2023spatial, huault2024scintillator, passoni2016toward, bin2015ion, bin2018enhanced, catrix2023stable, Lelievre2024, Lelivre2023ACC, PuyueloValdes2022ImplementationOA, kroll2022tumour, Chagovets2022ACH, Shou2025LaserdrivenPA, Tayyab2024LaserplasmaAP, Aurand2020, Higginson2015, Rosmej2025, Ziegler2024, zeil2010scaling, Margarone2012, McKenna2009, Zeil_2014, Busold_2013, Roth_2013, Labaune_2016, Helle_2016, Gauthier_2017, Rehwald_2023, Badziak_2001, Fuchs_2007, Tochitsky_2022, Huang2025, Pfotenhauer_2008, Maitrallain2024, Hegelich2013, fujii2003mev, mei2023energetic, tampo2010correlation, schoenwaelder2026time, rosmej2026enhanced, reija2024design, schollmeier2022investigation, Manuel2021}, are fitted using Eq. \ref{eq:spectrum_main} to determine $E_{\max}$ and $T_{e,0}$. They are reported in Fig. \ref{fig:Liter_rev} as color markers. No selection is made based on target properties: the dataset includes targets with different thicknesses and materials, liquid or solid, as well as targets with near-critical-density coatings. The lasers have either linear or circular polarization, intensities ranging from $4\times10^{16}$ to $6\times10^{22}~\mathrm{W\,cm^{-2}}$, different incidence angles and focal-spot sizes, and pulse durations ranging from $12~\mathrm{fs}$ to $1~\mathrm{ps}$. 

The linear trend predicted by Eq. \ref{eq:W_func} is superimposed on the experimental data as a black line, without introducing any free fitting parameter. Since both $T_{e,0}$ and $E_{\max}$ are related to experimental spectra, the agreement is evaluated separately along the two axes. This gives $R_Y^2=0.896$ for the prediction $E_{\max}\approx5.76\,T_{e,0}$ and $R_X^2=0.908$ for the inverse prediction $T_{e,0}=E_{\max}/5.76$. The residual dispersion can be partially attributed to the uncertainty in the diagnostics, a challenging aspect in laser-matter interaction experiments. Furthermore, in some of the experiments considered, additional
ion-acceleration mechanisms may have acted alongside TNSA, such as radiation-pressure acceleration \cite{Esirkepov2004, Henig2009}, breakout afterburner acceleration or other mechanisms associated with relativistic transparency \cite{Yin2011}, and collisionless shock acceleration \cite{Fiuza2012, Haberberger2012}. Their contribution may partly account for the deviations from the relationship introduced in this work. We also perform an orthogonal distance regression, assuming a linear relation constrained to pass through the origin, $E_{\max}=mT_{e,0}$. The regression yields $m=5.660\pm0.078$ with $R^2=0.90$, differing from the model prediction by only 1.8\%. Hence, the regression results are consistent with the model prediction and show that the proposed linear relationship provides a good overall description of the experimental dataset.

To further assess the applicability of the adiabatic expansion model to TNSA, we compare the initial electron temperatures $T_{e,0}$ inferred from proton-spectrum fits with the ponderomotive scaling \cite{Wilks1992}. The detailed results and discussion are presented in Methods Section \ref{sec:Methds_Pondermotive}. As shown in Fig. \ref{fig:Liter_rev_PS}, despite the uncertainty associated with the substantial scatter arising from heterogeneous laser and target conditions, the ponderomotive scaling captures the overall intensity-dependent trend of $T_{e,0}$. This result provides further evidence that proton acceleration in TNSA proceeds through adiabatic plasma expansion.

\section{Discussion and Conclusions}
Starting from the 1D adiabatic expansion \cite{MurakamiBasko2006}, our work introduces an analytical dynamic closure that determines the maximum ion energy in TNSA. The model assumes a quasi-neutral bulk, a spatially uniform electron temperature, and non-relativistic expansion. The dynamic closure associates ion-energy saturation with the loss of timescale separation between electron-energy redistribution and ion response. The main result is Eq. \ref{eq:W_func}, which fixes the proportionality factor between $E_{\mathrm{max}}$ and $T_{e,0}$ through the particle masses and charges, without prescribing an acceleration time. Within a complementary quasi-static picture, matching the effective electron velocity associated with the residual electron energy to the maximum ion velocity recovers the same relation. While both quasi-static \cite{PassoniLontano2004, PassoniLontano2008} and quasi-neutral expansion models \cite{Mora2005ThinFoil, MurakamiBasko2006} relate $E_{\mathrm{max}}$ to $T_{e,0}$, obtaining the same proportionality factor establishes an explicit analytical connection between these otherwise distinct descriptions of ion acceleration.


The non-relativistic treatment of the plasma expansion follows the same rationale underlying the work of Fuchs \textit{et al.} \cite{fuchs2006laser}: the primary relativistic effects of the laser-plasma interaction are incorporated into the definition of $T_{e,0}$ (i.e., the constant $T_e$ in \cite{fuchs2006laser}), whereas the conversion of electron thermal energy into ion kinetic energy then occurs predominantly in a kinematically classical regime owing to the intrinsically higher ion inertia. However, in \cite{fuchs2006laser}, an effective acceleration time is introduced to avoid the divergence of $E_{\mathrm{max}}$ owing to the isothermal treatment. Our closure replaces this additional parameter with a dynamic condition determined by the plasma itself.

The present formulation applies to a two-species plasma composed of electrons and a single ion species. In TNSA, it describes the leading proton population, with heavier target and contaminant ions approximated as a slowly evolving background. For example, Park \textit{et al.} \cite{park2022experimental} observed that $E_{\mathrm{max}}$ of co-accelerated protons and deuterons depends linearly on the electron temperature, with proportionality coefficients of \(5.6\pm0.26\) and \(3.16\pm0.18\), respectively. The proportionality coefficient for protons agrees with our result of 5.76, whereas the coefficient for deuterons is lower than that predicted by Eq. \ref{eq:W_func} for an isolated deuteron species. This comparison illustrates why the dynamic closure must be interpreted within the assumptions underlying its derivation. Significant deviations may arise from strong multi-species dynamics, insufficient bulk quasi-neutrality (see Methods Section \ref{sec:cont_influence}), a spatially non-uniform electron
temperature at the onset of the expansion, competing acceleration mechanisms such as radiation-pressure or shock acceleration, or prolonged electron heating.

Considering TNSA applications, coupling the present closure with models relating $T_{e,0}$ to laser and target parameters \cite{Wilks1992, pazzaglia2020theoretical, cialfi2016electron} can support experiment design and preliminary assessments of application feasibility. Knowledge of the proton cut-off and energy distribution is needed to estimate radioisotope \cite{maffini2023laser} and secondary neutron yields\cite{mirani2023laser}, X-ray emission in laser-driven PIXE \cite{mirani2021integrated, passoni2019superintense}, ion-induced material modification \cite{barberio2018laser} and the delivered dose in radiobiological experiments \cite{kroll2022tumour}. Regarding PIC simulations, Eq. \ref{eq:W_func} can help assess proton energy saturation, providing a consistency check alongside direct monitoring of $E_{\mathrm{max}}$. Moreover, systematic deviations in simulations or experiments can motivate investigation of additional acceleration mechanisms or departures from the model assumptions.

Beyond TNSA, the dynamic closure may provide a useful framework for investigating the mechanisms that saturate ion acceleration in other expanding plasmas. Relevant settings include laser-ablation plumes expanding into vacuum \cite{Murakami2005LimitedMass, gurlui2008experimental, bayerle2018sn, anisimov1993gas}, plasma expansion into depleted wake regions in space-plasma environments \cite{wright1985study, samir1983expansion}, and magnetic-nozzle plasma thrusters, where electron cooling accompanies plasma acceleration \cite{takahashi2018adiabatic}. A related connection arises in direct-drive inertial confinement fusion experiments, where a linear correlation between the maximum energy of fast protons and a hot-electron temperature inferred from ion spectra has been reported \cite{hicks2001observations}. Ultracold neutral plasmas provide a further controlled setting in which self-similar expansion driven by electron pressure and adiabatic cooling have been experimentally demonstrated \cite{laha2007experimental}. These similarities motivate testing the physical basis of the closure beyond laser-driven proton acceleration, even though they do not imply that Eq.~\eqref{eq:W_func} applies unchanged. In laser-ablation and fusion plasmas, collisions, evolving ionization, prolonged heating, and ion thermal pressure might require an extended description; in space plasmas and magnetic nozzles, magnetic confinement, continuous particle supply, and non-local electron transport can alter both the redistribution timescale and the electron thermodynamics. Extending the present result therefore requires identifying a suitable expansion regime and assessing whether the assumed geometry, thermodynamic closure, and separation of electron and ion timescales remain appropriate.


\section{Methods}
\subsection{Detailed calculations for quasi-neutral adiabatic expansion model of a finite plasma}\label{sec:Supp_model_details}
The expansion is treated as a 1D planar plasma fluid expansion.
\subsubsection{Starting equations}
The continuity equation for ions is
\begin{equation} \label{eq:ion_continuity}
	\frac{\partial n_i}{\partial t} + \frac{\partial}{\partial x} (n_i v_i) = 0\;, 
\end{equation}
where $n_i$ is the ion number density and $v_i$ the ion fluid velocity. The continuity equation for electrons is
\begin{equation} \label{eq:ele_continuity}
	\frac{\partial n_e}{\partial t} + \frac{\partial}{\partial x} (n_e v_e) = 0\;,
\end{equation}
where $n_e$ is the electron number density and $v_e$ the electron fluid velocity.
The momentum conservation for ions considering $T_i \simeq 0$, where $T_i$ is the ion temperature is
\begin{equation}\label{eq:ion_momentum}
	\frac{\partial v_i}{\partial t} + v_i\frac{\partial v_i}{\partial x} + \frac{Ze}{m_i} \frac{\partial \Phi}{\partial x}= 0\;, 
\end{equation}
where $Z$ is the ion charge, $m_i$ is the ion mass and $\Phi$ the electrostatic potential. The momentum conservation for electrons is
\begin{equation}\label{eq:ele_momentum}
	\frac{\partial v_e}{\partial t} + v_e\frac{\partial v_e}{\partial x} + \frac{1}{m_e n_e}\frac{\partial p_e}{\partial x}- \frac{e}{m_e} \frac{\partial \Phi}{\partial x}= 0\;, 
\end{equation}
where $m_e$ is the electron mass and $p_e$ the electron pressure.
Lastly, the Poisson equation is
\begin{equation}\label{eq:Poisson_full}
	\frac{\partial^2 \Phi}{\partial x^2} = \frac{e}{\epsilon_0}(n_e -Zn_i)\;, 
\end{equation}
where $\epsilon_0$ is the vacuum electric permittivity.

\subsubsection{Initial hypotheses}
We assume the electron temperature to be uniform in space, i.e.
$T_e=T_e(t)$. In a collisional plasma, this approximation is justified when thermal conductivity is high enough to smooth temperature gradients on a timescale shorter than the hydrodynamic expansion timescale \cite{Braginskii1965}. This simplification allows one to simplify the temperature dependence to $T_e(x,t) \simeq T_e(t)$. In non-collisional plasmas, in the case of the free-streaming heat flux carried by hot electrons, the condition
\begin{equation} \label{eq:heat_flux}
   \frac{L_p}{v_{e,\mathrm{th}}} = \frac{L_p\sqrt{m_e}}{\sqrt{2T_e}}\ll \frac{L_{\mathrm{exp}}}{c_s}
\end{equation}
is equivalent the criterion discussed by Mora and Pellat \cite{MoraPellat1979}, where $L_p$ is the characteristic plasma length and $L_{\mathrm{exp}}$ is the characteristic expansion length usually coinciding with the electron Debye length $\lambda_{D,e}$.

We assume isentropic adiabatic flow, i.e., the relation between temperature and density can be expressed as a polytropic law such that:
\begin{equation}
	\frac{T_e}{T_{e,0}} = \biggl(\frac{n_e(0,t)}{n_{e,0}}\biggr)^{\gamma - 1}\;, 
\end{equation}
where $T_{e,0}$ is the initial electron temperature, $n_e(0,t)$ is the electron number density evaluated at $x=0$, $n_{e,0}$ is the initial ($t=0$) electron number density at $x=0$, and $\gamma$ is the polytropic index of the transformation. In the case of a 1D adiabatic expansion, $\gamma = 3$.

Starting from $t=0$, the plasma is supposed to perform a self-similar motion. In this case, the \textit{ansatz} for the self-similar fluid motion can be used by considering a self-similar coordinate defined as follows:
\begin{equation} \label{eq:self_sim_coord}
    \xi = \frac{x}{R(t)} \;\; \text{,} \;\; \overset{.}{R}(t) = \frac{dR(t)}{dt} \;\; \text{and} \;\; \overset{..}{R}(t) = \frac{d^2R(t)}{dt^2} \;,
\end{equation}
where $R(t)$ is the plasma self-similar size parameter. With this self-similar variable, the time and space derivatives can be defined as:
\begin{align}
    &\frac{d\xi}{dt} = -\frac{\overset{.}{R}(t)}{R^2(t)}x = -\frac{\overset{.}{R}(t)}{R}\xi\;, \label{eq:d_epx_dt}\\
    &\frac{d\xi}{dx} = \frac{1}{R(t)}\;, \label{eq:d_epx_dx}\\
    &\frac{\partial}{\partial t} = \frac{\partial\xi}{\partial t} \frac{d}{d\xi} = -\frac{\overset{.}{R}(t)}{R(t)}\xi \frac{d}{d\xi}\;,\\
    &\frac{\partial}{\partial x} = \frac{\partial\xi}{\partial x} \frac{d}{d\xi} = \frac{1}{R(t)}\frac{d}{d\xi}\;.
\end{align}
The following \textit{ansatz} can be used:
\begin{align}
    &v_i = v_e = \overset{.}{R}\xi \label{eq:vel_norm}\;,\\
    &n_e = n_{e,0} \frac{R_0} {R(t)}N_e(\xi)\;\;\text{with}\;\;N_e(0)=1 \label{eq:ele_dens_norm}\;,\\
    &Zn_i = n_{e,0} \frac{R_0}{R(t)}N_i(\xi)\;\;\text{with}\;\;N_i(0)=1 \;, \label{eq:ion_dens_norm}
\end{align}
where $R_0$ is the plasma size at $t=0$, $N_e(\xi)$ is the normalized electron density, and $N_i(\xi)$ is the normalized ion density. 
In case of quasi-neutral approximation one can consider:
\begin{equation}
    n_e \simeq Z\,n_i \equiv n \qquad N_e(\xi) = N_i(\xi) \equiv N(\xi)\;,
\end{equation}
thus, simplifying the continuity equation to a single fluid equation with a single fluid velocity $v$:
\begin{equation}
	\frac{\partial n}{\partial t} + \frac{\partial}{\partial x} (n v) = 0\;.
\end{equation}
By using the \textit{ansatz} for the self-similar expansion in the quasi-neutral approximation, one can verify that the continuity equation is satisfied.

\subsubsection{Analytical solution from momentum equations}
By using the \textit{ansatz} in the momentum equations one can derive the self-similar solution for the 1D planar adiabatic expansion in the quasi-neutral regime.
Starting from the ion momentum Eq. \ref{eq:ion_momentum}, and using the relations \ref{eq:vel_norm} and \ref{eq:d_epx_dt} one can obtain a formulation for the electric field:
\begin{equation} \label{el.field}
    -\frac{\partial \Phi}{\partial x}=\frac{m_i}{Ze}\xi\overset{..}{R}(t)\;.
\end{equation}
By considering as per an ideal gas $p_e=n_eT_e(t)$ and considering $T_e(t)$ independent from the spatial coordinate, the electron momentum Eq. \ref{eq:ele_momentum} can be simplified as follows:
\begin{equation}
    \frac{\partial v_e}{\partial t} + v_e\frac{\partial v_e}{\partial x} + \frac{T_e}{m_e n_e}\frac{\partial n_e}{\partial x}- \frac{e}{m_e} \frac{\partial \Phi}{\partial x}= 0
\end{equation}
Using then  Eq. \ref{el.field}, one obtains:
\begin{equation}
    \frac{\partial v_e}{\partial t} + v_e\frac{\partial v_e}{\partial x} + \frac{T_e(t)}{m_e n_e}\frac{\partial n_e}{\partial x}+ \frac{m_i}{Zm_e}\xi\overset{..}{R}(t)= 0\;,
\end{equation}
which by using the \textit{ansatz} (see Eq. \ref{eq:vel_norm}, \ref{eq:d_epx_dx}, \ref{eq:d_epx_dt} and \ref{eq:ele_dens_norm}) becomes:
\begin{equation}
    \xi\overset{..}{R}(t)\biggl(1+\frac{Zm_e}{m_i}\biggr)=-\frac{ZT_e(t)}{m_i}\frac{1}{R(t)}\frac{d}{d\xi}\bigl\{\ln[N(\xi)]\bigr\}\;.
\end{equation}
By the last equation, one can obtain a separable partial differential equation as follows:
\begin{equation}
\label{sep.PDE}
    \frac{m_i}{ZT_e(t)}R(t)\overset{..}{R}(t)\Bigl(1+\frac{Zm_e}{m_i}\Bigr) = -\frac{1}{\xi N(\xi)}\frac{dN(\xi)}{d\xi}=B \;,
\end{equation}
where $B$ must be a constant.
Focusing on the spatial part of Eq. \ref{sep.PDE}, one can solve the equation for $\xi$:
\begin{equation}
    \int_1^N\frac{dN'}{N'} = -B\int_0^{\xi}\xi 'd\xi '\;,
\end{equation}
whose solution is
\begin{equation}\label{spatial}
    N(\xi)=\exp{\left(-\frac{B}{2}\xi^2\right)}\;,
\end{equation}
obtaining, thus, a relation for the spatial part of the density.
Focusing on the temporal part of Eq. \ref{sep.PDE}:
\begin{equation}
\label{start.t}
    \frac{m_i}{ZT_e(t)}R(t)\overset{..}{R}(t)\Bigl(1+\frac{Zm_e}{m_i}\Bigr)=B\;,
\end{equation}
simplification can be made by considering the adiabatic hypothesis for the temperature and Eq. \ref{eq:ele_dens_norm}:
\begin{equation} \label{eq:Temp_ele_trend}
    T_e(t) = T_{e,0}\biggl[\frac{n_e(t,0)}{n_{e,0}}\biggr]^2=
    T_{e,0}\biggl[\frac{R_0}{R(t)}\biggr]^2\;,
\end{equation}
which can be used in Eq. \ref{start.t} to obtain:
\begin{equation} \label{eq:temp_part_dens}
    \frac{m_i}{ZT_{e,0}}\frac{R^2(t)}{R_0^2}R(t)\overset{..}{R}(t)\Bigl(1+\frac{Zm_e}{m_i}\Bigr)=B\;.
\end{equation}
By considering then the ion acoustic velocity $c_s\simeq\sqrt{ZT_e/m_i}$, one can rewrite the equation in terms of $c_s$ evaluated at $t=0$ (i.e., $c_{s,0}$):
\begin{equation}
    \frac{R^3(t)}{c_{s,0}^2R_0^2}\overset{..}{R}(t)\Bigl(1+\frac{Zm_e}{m_i}\Bigr)=B\;,
\end{equation}
which for $m_e\ll m_i$ can be simplified to:
\begin{equation}
\label{equationTemp}
    R^3(t)\overset{..}{R}(t)\simeq c_{s,0}^2\,R_0^2\,B\;.
\end{equation}
Since $dR(t)=\overset{.}{R}(t)\,dt$, then $\overset{..}{R}(t)= \overset{.}{R}\,d\overset{.}{R}(t)/dR(t)$
which by substituting in Eq. \ref{equationTemp}:
\begin{equation}\label{eq:int_temp_part}
    \overset{.}{R}(t)d\overset{.}{R}(t)=\frac{B\,c_{s,0}^2\,R_0^2}{R^3(t)}dR
\end{equation}
Integrating Eq. \ref{eq:int_temp_part} yields:
\begin{equation}
    \int_0^{\overset{.}{R}(t)}\overset{.}{R}'(t)d\overset{.}{R}'(t) = B\,c_{s,0}^2\,R_0^2\int_{R_0}^{R(t)}\frac{dR'(t)}{R'^3(t)}
\end{equation}
and we obtain an expression for the time derivative of $R(t)$, with initial conditions $R(0)=R_0$ and $\dot R(0)=0$:
\begin{equation}
    \overset{.}R(t) = \pm\sqrt{B\,c_{s,0}^2\biggl\{1-\biggl[\frac{R_0}{R(t)}\biggr]^2\biggr\}}
\end{equation}
Considering an expansion process, $\overset{.}{R}(t)\geq0$, thus, only the positive branch can be considered valid. In this case, one obtains a separable ordinary differential equation, which can be integrated as:
\begin{equation}
    \sqrt{B}\,c_{s,0}\int_0^tdt'=\int_{R_0}^{R(t)}\frac{R'dR'}{\sqrt{R'^2-R_0^2}}
\end{equation}
to give:
\begin{equation} \label{eq:R_evol_one_temp}
    R(t) = \pm\sqrt{R_0^2 + B\,c_{s,0}^2\,t^2}\;.
\end{equation}
Since $R(t)$ represents the physical characteristic plasma size of the plasma, only the positive branch must be considered valid. Moreover, in the long-time limit ($t\to\infty$), one may use the approximation $R(t) \approx \sqrt{B}\,c_{s,0}\,t$.

By considering the \textit{ansatz} one can, then, retrieve the long-time solutions for $n(x,t)$ and $v(x,t)$ as:
\begin{align}
    &n(x,t)=\frac{n_{e,0}R_0}{\sqrt{B}\,c_{s,0}t}\exp{\left(-\frac{x^2}{2\,c^2_{s,0}\,t^2}\right)}=\sqrt{\frac{n^2_{e,0}\,R^2_0\,m_i}{B\,Z\,T_{e,0}t^2}}\,\exp{\left(-\frac{m_ix^2}{2\,Z\,T_{e,0}t^2}\right)} \label{eq:plasma_profile}\\
    &v(x,t) = x\frac{\overset{.}{R}(t)}{R(t)}=x\frac{B\,c^2_{s,0}t}{R_0^2+B\,c^2_{s,0}t^2}\sim \frac{x}{t}
\end{align}
\subsubsection{Calculation of the ion energy spectrum} \label{sec:compute_en_spectrum}
Considering the computed solutions, one can derive the number of particles per unit area in a $dx$ as:
\begin{equation}\label{spectr1}
    dN_i
    =n_i\,dx
    =\frac{n_{e,0}}{Z}\frac{R_0}{R(t)}N(\xi)\,dx
    =\frac{n_{e,0}R_0}{Z}N(\xi)\,d\xi
    =\mathcal{N}_{i,0}\exp{\left(-\frac{B\xi^2}{2}\right)}\,d\xi,
\end{equation}
where $N_{i,0}=n_{e,0}R_0/Z$ is an ion surface-density normalization factor. 

Knowing then that the limit for $t\rightarrow+\infty$ of $v_i$ is $v_i = \xi\overset{.}{R}(t)\approx\xi\sqrt{B}\,c_{s,0}$, one can compute the kinetic energy $E$ in the non-relativistic limit as
\begin{equation}
    E=\frac{1}{2}m_iv_i^2=\frac{1}{2}\,B\,m_ic^2_{s,0}\xi^2\,,\text{ thus,}\;\;\xi=\sqrt{\frac{2E}{m_i\,B\,c^2_{s,0}}}\;\;\text{and}\;\;d\xi=\frac{d\xi}{dE}dE=\sqrt{\frac{1}{2m_iBc_{s,0}^2E}}dE.
\end{equation}
By substituting in Eq. \ref{spectr1} and considering $c_{s,0}=\sqrt{ZT_{e,0}/m_i}$ one finally retrieves:
\begin{equation} \label{eq:spectrum}
        \frac{dN_i}{dE}=\frac{N_{i,0}}{\sqrt{2m_i\,B\,c_{s,0}^2E}}\exp{\left(-\frac{E}{m_ic_{s,0}^2}\right)}= \frac{N_{i,0}}{\sqrt{2\,B\,E\,Z\,T_{e,0}}} \exp{\left(-\frac{E}{ZT_{e,0}}\right)}
\end{equation}
\subsubsection{Calculation of the front position}
By considering now the electrostatic potential from Eq. \ref{el.field} and the results of Eq. \ref{equationTemp}, one obtains the electric field as:
\begin{equation}
\label{aaaa}
    -\frac{\partial \Phi}{\partial x}=\frac{m_i}{Ze}\xi\overset{..}{R}(t)=\frac{m_i}{Ze}\xi B\frac{R^2_0c^2_{s,0}}{R^3(t)}\;.
\end{equation}
By defining now $\Psi=e\Phi/T_e(t)$ one writes
\begin{equation}
\label{eeeee}
    \frac{\partial\Phi}{\partial x} = \frac{T_e(t)}{e}\frac{\partial\Psi}{\partial x}=\frac{T_e(t)}{eR(t)}\frac{d\Psi}{d\xi}\;.
\end{equation}
By comparing Eq. \ref{eeeee} and Eq. \ref{aaaa}, and considering the adiabatic hypothesis in Eq. \ref{eq:Temp_ele_trend} one obtains:
\begin{equation} \label{psi}
\Psi(\xi)=-\frac{B}{2}\xi^2
\end{equation}
for $\Psi(0)=0$.
This quadratic potential describes the quasi-neutral bulk. It is not extended into the electron sheath, where the ion density vanishes and Poisson's equation must be solved explicitly. At each time, we construct an instantaneous sheath solution and match it to the bulk at $\xi=\xi_f(t)$.

In the sheath region, $\xi>\xi_f(t)$, we set $n_i=0$.
Assuming that the electrons retain the bulk temperature $T_e(t)$
and neglecting their inertia, the electron momentum equation gives
\begin{equation}
    \frac{\partial \ln n_e}{\partial x}
    =
    \frac{e}{T_e(t)}\frac{\partial\Phi}{\partial x}.
\end{equation}
Matching the electron density to the bulk therefore yields
\begin{equation}
    n_{e,s}(\xi,t)=n_0(t)\exp{\left(\Psi_s(\xi,t)\right)},
    \qquad
    \Psi_s=\frac{e\Phi_s}{T_e(t)},
\end{equation}
where $n_0(t)=n_{e,0}R_0/R(t)$ and the potential reference
is chosen such that $\Phi(0,t)=0$.

Poisson's equation in the sheath becomes
\begin{equation}
    \frac{T_e(t)}{R^2(t)}
    \frac{\partial^2\Psi_s}{\partial\xi^2}
    =
    \frac{e^2n_0(t)}{\epsilon_0}\exp{\left(\Psi_s\right)}.
\end{equation}
Introducing
\begin{equation}
    \lambda_{D,e}^2(t)
    =\frac{\epsilon_0T_e(t)}{e^2n_0(t)},
    \qquad
    \epsilon(t)=\frac{\lambda_{D,e}^2(t)}{R^2(t)},
\end{equation}
we obtain
\begin{equation}
    \epsilon(t)\frac{\partial^2\Psi_s}{\partial\xi^2}
    =\exp{\left(\Psi_s\right)}.
\end{equation}

Multiplying by $\partial\Psi_s/\partial\xi$ and integrating
at fixed time gives
\begin{equation}
    \frac{\epsilon(t)}{2}
    \left(\frac{\partial\Psi_s}{\partial\xi}\right)^2
    =\exp{\left(\Psi_s\right)}+C(t).
\end{equation}
The boundary conditions $\Psi_s\to-\infty$ and
$\partial\Psi_s/\partial\xi\to0$ as $\xi\to+\infty$
give $C(t)=0$. Continuity of the potential and the electric field at the ion front
requires
\begin{equation}
    \Psi_s(\xi_f,t)=-\frac{B}{2}\xi_f^2,
    \qquad
    \left.\frac{\partial\Psi_s}{\partial\xi}\right|_{\xi_f}
\end{equation}
Substitution into the first integral yields
\begin{equation}\label{eq:eps_f_solution_oneT}
    \frac{\epsilon(t)}{2}B^2\xi_f^2
    =\exp{\left(-\frac{B}{2}\xi_f^2\right)}.
\end{equation}
for which the solution for $\xi_f^2$ can be computed through the Lambert function:
\begin{equation}
\label{csif2}
    \xi_f^2 = \frac{2}{A}W\Bigl(\frac{1}{B\epsilon(t)}\Bigr)=\frac{2}{B}W\Bigl(\frac{R^2(t)}{B\lambda_{D,e}^2(t)}\Bigr)=\frac{2}{B}W\Bigl(\frac{R^2(t)e^2n_0(t)}{B\epsilon_0T_e(t)}\Bigr)=\frac{2}{B}W\Bigl(\frac{e^2n_{e,0}R^3(t)}{B\epsilon_0T_{e,0}R_0}\Bigr)\;.
\end{equation}
The front position in the self-similar coordinates slowly diverges to infinity, implying the maximum ion energy diverges too. In the late-time regime $R(t)\gg R_0$, the expansion velocity satisfies $\dot{R}(t)\simeq\sqrt{B}\,c_{s,0}$. Evaluating the corresponding ion kinetic energy at the matching position $\xi_f(t)$ therefore gives
\begin{equation}\label{emax}
    E_{\max}=\frac{1}{2}m_i\,B\,c_{s,0}^2\xi_f^2
    =\frac{B}{2}ZT_{e,0}\xi_f^2
    =ZT_{e,0}W\Bigl(\frac{R^2(t)}{B\lambda_{D,e}^2(t)}\Bigr).
    \;
\end{equation}

\subsection{Two-temperature electron population}
\label{sec:two_temperature_model}
Here, we briefly summarize the extension of the model presented above to the case of two electron populations with hot- and cold-electron densities $n_h$ and $n_c$, respectively. Both populations are assumed to have spatially uniform temperatures $T_h$ and $T_c$. Their initial densities at $x=0$ are $n_{h,0}$ and $n_{c,0}$, while $\chi_c=n_{c,0}/n_{h,0}$ and $\theta_h=T_h/T_c=T_{h,0}/T_{c,0}>1$ are the initial central density ratio and temperature ratio, respectively. Each electron population satisfies its own continuity and momentum equations (see Eqs.~\ref{eq:ele_continuity} and \ref{eq:ele_momentum}); the ion momentum equation is given by Eq.~\ref{eq:ion_momentum}, while Poisson's equation reads
\begin{equation}\label{eq:twoT_ion_poisson}
    \frac{\partial^2\Phi}{\partial x^2}
    =
    \frac{e}{\epsilon_0}\left(n_h+n_c-Zn_i\right).
\end{equation}
Both populations are assumed to obey the same polytropic law, corresponding to a one-dimensional adiabatic expansion ($\gamma=3$):
\begin{equation}
    \frac{T_h}{T_{h,0}}
    =
    \left(\frac{n_h(0,t)}{n_{h,0}}\right)^2,
    \qquad
    \frac{T_c}{T_{c,0}}
    =
    \left(\frac{n_c(0,t)}{n_{c,0}}\right)^2.
    \label{eq:twoT_polytropic}
\end{equation}
Assuming the same self-similar coordinate defined in Eq.~\ref{eq:self_sim_coord}, the \textit{ansatz} can be written as
\begin{align}
    &v_i=v_h=v_c=\dot{R}(t)\xi,\\
    &n_h(x,t)=n_{h,0}\frac{R_0}{R(t)}N_h(\xi),
    \qquad N_h(0)=1,\\
    &n_c(x,t)=n_{h,0}\frac{R_0}{R(t)}N_c(\xi),
    \qquad N_c(0)=\chi_c,\\
    &Zn_i(x,t)=n_{h,0}\frac{R_0}{R(t)}N_i(\xi).
    \label{eq:twoT_density_ansatz}
\end{align}

In the quasi-neutral approximation, the ion density is given by the sum of the two electron densities:
\begin{equation}
    Zn_i=n_h+n_c,
    \qquad
    N_i(\xi)=N_h(\xi)+N_c(\xi).
\end{equation}
As in the single-temperature case, the self-similar \textit{ansatz} automatically satisfies the continuity equation for each population. The ion momentum equation is the same as in the single-electron-temperature case, as is the formulation of the electric field given by Eq.~\ref{el.field}. Following the same steps as in the previous derivation, the momentum equations of the two electron populations yield two separable partial differential equations analogous to Eq.~\ref{sep.PDE}:
\begin{equation}\label{sep.PDE_two_temp}
    \frac{m_i}{ZT_j(t)}R(t)\ddot{R}(t)
    \left(1+\frac{Zm_e}{m_i}\right)
    =
    -\frac{1}{\xi N_j(\xi)}
    \frac{dN_j(\xi)}{d\xi}
    =
    B_j,
    \qquad j=h,c.
\end{equation}
Here, $B_h$ and $B_c$ are constants satisfying $B_c=\theta_h B_h$. The two electron populations have different spatial profiles but share the same temporal evolution $R(t)$. Integrating the spatial part of Eq.~\ref{sep.PDE_two_temp} and imposing $N_h(0)=1$ and $N_c(0)=\chi_c$ for the hot and cold electrons, respectively, yields the solutions analogous to Eq.~\ref{spatial}:
\begin{equation}\label{eq:twoT_ele_spatial}
    N_h(\xi) = \exp({\left(-\frac{B}{2}\xi^2\right)},
    \qquad
    N_c(\xi)=\chi_c\,\exp{\left(-\frac{B\theta_h}{2}\xi^2\right)},
\end{equation}
where $B\equiv B_h$ has been defined.

At the plasma center, the density \textit{ansatz} gives:
\begin{equation}
    \frac{n_h(0,t)}{n_{h,0}}
    =
    \frac{n_c(0,t)}{n_{c,0}}
    =
    \frac{R_0}{R(t)}.
\end{equation}
The assumption of adiabatic temperature evolution therefore yields:
\begin{equation}\label{eq:twoT_hot_temperature}
    \frac{T_h(t)}{T_{h,0}}
    =
    \frac{T_c(t)}{T_{c,0}}
    =
    \left[\frac{R_0}{R(t)}\right]^2.
\end{equation}
It follows immediately that $T_h(t)/T_c(t)=\theta_h$ remains constant. The temporal part can be obtained from the hot-electron equation, i.e., Eq.~\ref{sep.PDE_two_temp} with $j=h$, following the same steps used to derive Eq.~\ref{eq:R_evol_one_temp} from Eq.~\ref{eq:temp_part_dens}. For $m_e\ll m_i$, the equation governing the temporal evolution of $R(t)$ is
\begin{equation}
    R^3(t)\ddot{R}(t)
    \simeq
    B\,c_{s,h0}^2R_0^2.
    \label{eq:twoT_R_equation}
\end{equation}
The resulting characteristic physical size of the plasma is
\begin{equation}\label{eq:twoT_R_solution}
    R(t)
    =
    \sqrt{R_0^2+B\,c_{s,h0}^2t^2},
\end{equation}
where $c_{s,h0}=\sqrt{ZT_{h,0}/m_i}$ is the initial ion-acoustic velocity associated with the hot-electron population.

Substituting the spatial and temporal solutions into the similarity \textit{ansatz}, the two electron density profiles become
\begin{align}
    n_h(x,t)
    &=
    n_{h,0}\frac{R_0}{R(t)}
    \exp{\left( -\frac{B}{2}\frac{x^2}{R^2(t)}\right)},
    \label{eq:twoT_hot_density_final}\\
    n_c(x,t)
    &=
    \chi_c n_{h,0}\frac{R_0}{R(t)}
    \exp{\left(-\frac{B\theta_h}{2}\frac{x^2}{R^2(t)}\right)}.
    \label{eq:twoT_cold_density_final}
\end{align}
The quasi-neutral ion density is therefore
\begin{equation}\label{eq:twoT_ion_density_final}
    n_i(x,t)
    =
    \frac{n_{h,0}}{Z}\frac{R_0}{R(t)}
    \left[\exp{\left(-\frac{B}{2}\frac{x^2}{R^2(t)}\right)} +
        \chi_c\,\exp{\left(-\frac{B\theta_h}{2}\frac{x^2}{R^2(t)}\right)}
    \right].
\end{equation}

Using these solutions and the number of ions per unit area, $dN_i=n_i\,dx$, contained within an interval $dx$, the ion energy spectrum can be derived by following the same procedure presented in Section~\ref{sec:compute_en_spectrum}:
\begin{equation}\label{eq:twoT_spectrum}
    \frac{dN_i}{dE}
    =
    \frac{N_{h,0}}{\sqrt{2BZT_{h,0}E}}
    \left[
        \exp{\left(-\frac{E}{ZT_{h,0}}\right)} +\chi_c\,\exp{\left(-\frac{E}{ZT_{c,0}}\right)}
    \right]
\end{equation}
where $N_{h,0}=n_{h,0}R_0/Z$ is the ion surface-density normalization associated with the hot-electron density scale. The ion spectrum is thus the sum of two $1/\sqrt{E}$-weighted exponential components. The cold population may dominate the low-energy part, whereas the high-energy tail is controlled by the hot population.

To calculate the ion-front position and maximum energy, we introduce the electrostatic potential normalized to the hot- and cold-electron temperatures:
\begin{equation}
    \Psi_h(\xi)=\frac{e\Phi}{T_h(t)},
    \qquad
    \Psi_c(\xi)=\theta_h\Psi_h(\xi),
\end{equation}
respectively. Using Eq.~\ref{el.field} for the electric field together with Eqs.~\ref{eq:twoT_hot_temperature} and \ref{eq:twoT_R_equation}, one obtains, as in the single-temperature case,
\begin{equation}
    \Psi_h(\xi)
    =
    -\frac{B}{2}\xi^2.
    \label{eq:twoT_hot_potential_bulk}
\end{equation}
In the sheath region, $\xi>\xi_f$, the ion density vanishes. Neglecting electron inertia, the electron momentum equations give
\begin{equation}
    n_h(\xi,t)
    =
    n_h(0,t)\exp{\left(\Psi_h\right)},
    \qquad
    n_c(\xi,t)
    =
    \chi_c n_h(0,t)\exp{\left(\theta_h\Psi_h\right)}.
    \label{eq:twoT_sheath_densities}
\end{equation}
Poisson's equation in the sheath therefore becomes
\begin{equation}\label{eq:twoT_sheath_poisson}
    \epsilon_h\frac{d^2\Psi_h}{d\xi^2}
    =\exp{\left(\Psi_h\right)} + \chi_c\,\exp{\left(\theta_h\Psi_h\right)},
\end{equation}
where $\epsilon_h(t)=\lambda_{D,h}^2(t)/R^2(t)$ and
\begin{equation}
    \lambda_{D,h}(t)
    =
    \sqrt{\frac{\epsilon_0T_h(t)}{e^2n_h(0,t)}}
\end{equation}
is the time-dependent Debye length associated with the hot-electron population. Imposing continuity of both the potential and the electric field at the ion front,
\begin{equation}
    \Psi_h(\xi_f)
    =
    -\frac{B}{2}\xi_f^2,
    \qquad
    \left.
    \frac{d\Psi_h}{d\xi}
    \right|_{\xi_f}
    =
    -B\xi_f,
\end{equation}
one obtains
\begin{equation}
\label{eq:twoT_front_murakami}
    \frac{
        \xi_f^2\,\exp{\left(B\xi_f^2/2\right)}
    }{
        1+\dfrac{\chi_c}{\theta_h}\,
        \exp{\left(-(\theta_h-1)B\xi_f^2/2\right)}
    }
    =
    \frac{2R^2(t)}{B^2\lambda_{D,h}^2(t)}.
\end{equation}
This is the two-temperature analogue of the single-temperature front equation, Eq.~\ref{eq:eps_f_solution_oneT}. Unlike the single-temperature expression, it cannot generally be inverted in terms of a single Lambert $W$ function.

Finally, the asymptotic maximum ion energy is
\begin{equation}\label{eq:twoT_emax}
    E_{\max}
    =
    \frac{1}{2}m_i\,B\,c_{s,h0}^2\xi_f^2
    =
    \frac{B}{2}ZT_{h,0}\xi_f^2.
\end{equation}
If the second term in the denominator on the left-hand side of Eq.~\ref{eq:twoT_front_murakami} is negligible compared with unity, Eqs.~\ref{csif2} and \ref{emax} for the single-temperature case are recovered.

\begin{figure}[t!]
    \centering
    \includegraphics[width=0.8\textwidth]{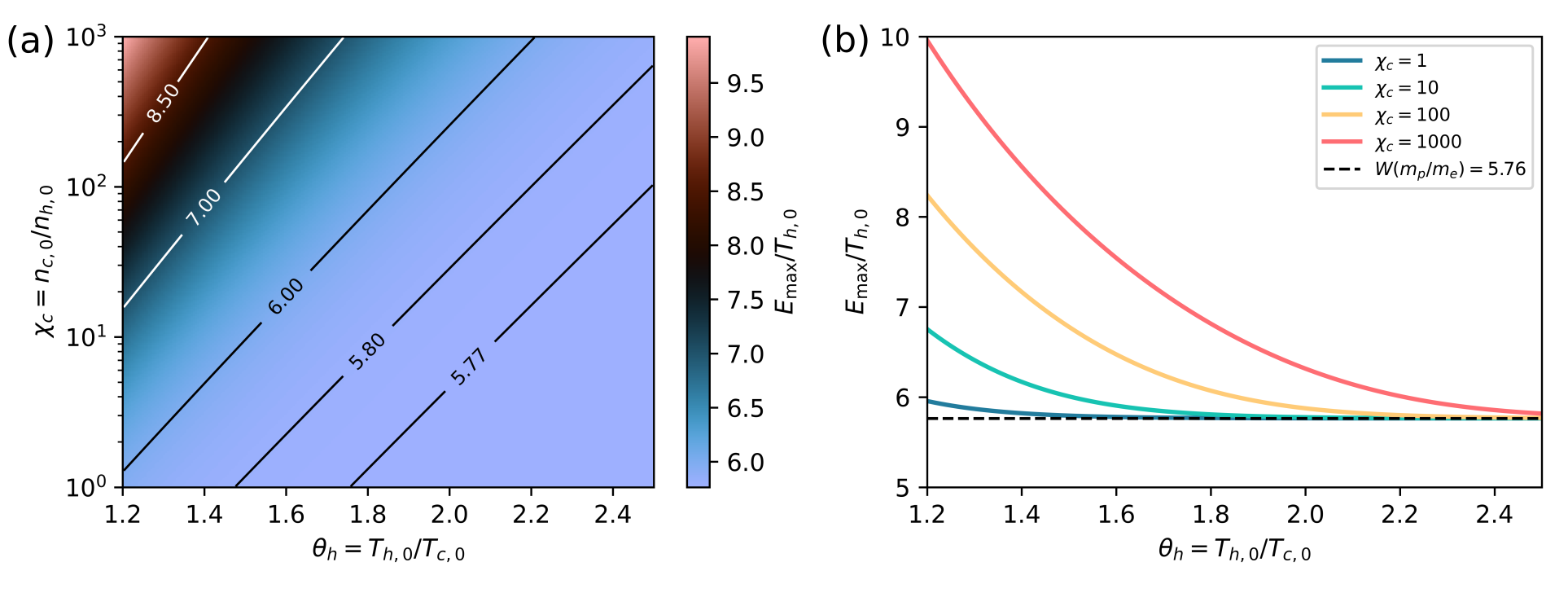}
    \caption{\textbf{Two-temperature closure.} \textbf{(a)} Normalized maximum ion energy $E_{\max}/T_{h,0}$ as a function of the initial temperature ratio $\theta_h=T_{h,0}/T_{c,0}$ and density ratio $\chi_c=n_{c,0}/n_{h,0}$. Solid lines denote selected iso-energy contours. \textbf{(b)} $E_{\max}/T_{h,0}$ as a function of $\theta_h$ for different values of $\chi_c$. The black dashed line indicates the single-hot-temperature limit, $W(m_p/m_e)\simeq 5.76$.}
    \label{fig:temp_supp}
\end{figure}

To assess the influence of the cold-electron population on the maximum ion energy, Eq.~\eqref{eq:twoT_front_murakami} is solved over a broad range of the temperature ratio $\theta_h=T_h/T_c$ and of the central-density ratio $\chi_c=n_{c,0}/n_{h,0}$. We impose $R^2(t)/[B\lambda_{D,h}^2(t)]=m_p/m_e \simeq 1836$, adopting the single-hot-electron dynamic closure for protons, in Eq. \ref{eq:twoT_front_murakami}. The results for $\xi_f$ are substituted in Eq.\ref{eq:twoT_emax} to retrieve $E_{\max}/(ZT_{h,0})$. The two-temperature solution always predicts a value of $E_{\max}/(ZT_{h,0})$ equal to or larger than the hot-electron-only result (see Fig. \ref{fig:temp_supp}). As the temperature ratio increases, however, the cold-electron contribution at the ion front is exponentially suppressed. Consequently, all curves converge rapidly to the single-hot-temperature prediction, independently of the central-density ratio. At $\theta_h=2.5$, even the case $\chi_c=10^3$ differs from the hot-electron-only prediction by only about $1\%$. This supports the use of the hot-electron temperature in the single-temperature closure for the calculation of the maximum ion energy. Note that this result does not imply that the cold-electron population is irrelevant to the overall expansion. The cold component may still dominate the electron density and the low-energy part of the ion spectrum. The present analysis shows that its contribution to the sheath matching at the ion front, and hence to the maximum ion energy,
becomes negligible because of its faster spatial decay. Lastly, the analysis is restricted to $\theta_h\geq 1.2$, since for smaller temperature ratios the two electron populations become weakly distinguishable and the interpretation in terms of a two-temperature distribution loses physical meaning.

\subsection{Kinetic temperature calculation from PIC} \label{sec_supp:PIC_temp_calc}
The local electron temperature is estimated from the second moment of the electron distribution in the local particle rest frame. A collective velocity is determined in each spatial bin, and the particle momenta are Lorentz-transformed to the corresponding Eckart frame. A scalar pressure-equivalent temperature is then obtained from the trace of the pressure tensor divided by three times the electron number density in that frame. This procedure does not assume a Maxwellian distribution or pressure isotropy.
The macroparticle dimensionless velocities are
\begin{equation}
    \bm{\beta}_i = \frac{\bm{p}_i}{m_ec\,\gamma_i},
    \qquad
    \gamma_i = \sqrt{1+\frac{|\bm{p}_i|^2}{m_e^2c^2}},
\end{equation}
where $\bm{p}_i$ is its momentum and $\gamma_i$ is its Lorentz factor evaluated in the laboratory frame. The local collective electron velocity is defined from the particle number flux, corresponding to the Eckart frame. Within a grid cell of volume $\Delta V_x$, it is estimated as
\begin{equation}
    \bm{\beta}_E(\bm{x})
    =
    \frac{
        \displaystyle\int_{\Delta V_{\bm{x}}} d^3r
        \int d^3p\,\bm{\beta}(\bm{p})f_e(\bm{r},\bm{p})
    }{
        \displaystyle\int_{\Delta V_{\bm{x}}} d^3r
        \int d^3p\,f_e(\bm{r},\bm{p})
    }
    \simeq
    \frac{
        \displaystyle\sum_{i=1}^{N_p} w_i\bm{\beta}_i
    }{
        \displaystyle\sum_{i=1}^{N_p} w_i
    },
\end{equation}
where $f_e$ is the electron distribution function and $w_i$ is the statistical weight of the $i$-th macroparticle. The collective Lorentz factor is
\begin{equation}
    \Gamma_E(\bm{x})
    = \frac{1}{\sqrt{1-|\bm{\beta}_E(\bm{x})|^2}},
\end{equation}
A single collective velocity $\bm{\beta}_E(\bm{x})$ is assigned to each cell. Introducing the dimensionless momentum $\bm{u}=\bm{p}/(m_ec)$, the momentum in the local Eckart frame is obtained through the Lorentz transformation
\begin{equation}
    \bm{u}'
    =
    \bm{u}
    +
    \left[
        \frac{\Gamma_E-1}{\beta_E^2}
        \left(\bm{\beta}_E\cdot\bm{u}\right)
        -\Gamma_E\gamma
    \right]\bm{\beta}_E,
    \qquad
    \gamma=\sqrt{1+|\bm{u}|^2},
\end{equation}
where $\beta_E^2=|\bm{\beta}_E|^2$, and $\bm{u}'=\bm{u}$ when $\beta_E=0$. Primes denote quantities expressed in the local Eckart frame.

The trace of the electron pressure tensor in this frame is estimated from the laboratory-frame distribution as
\begin{equation}
    \operatorname{tr}\bm{P}'_e(\bm{x})
    =
    \frac{m_ec^2}{\Delta V_{\bm{x}}}
    \int_{\Delta V_{\bm{x}}} d^3r
    \int d^3p\,
    \frac{|\bm{u}'|^2}{\gamma}
    f_e(\bm{r},\bm{p}).
\end{equation}
The laboratory-frame particle Lorentz factor $\gamma$ appears in the denominator because the integration uses laboratory-frame momentum coordinates: for particles of fixed mass, the momentum-space measure $d^3p/\gamma$ is Lorentz invariant.

Defining the cell-averaged laboratory electron density as
\begin{equation}
    n_{e,\mathrm{lab}}(\bm{x})
    =
    \frac{1}{\Delta V_{\bm{x}}}
    \int_{\Delta V_{\bm{x}}} d^3r
    \int d^3p\,f_e(\bm{r},\bm{p}),
\end{equation}
the discrete pressure estimate becomes
\begin{equation}
    \operatorname{tr}\bm{P}'_e(\bm{x})
    \simeq
    m_ec^2 n_{e,\mathrm{lab}}(\bm{x})
    \frac{
        \displaystyle\sum_{i=1}^{N_p}
        w_i\frac{|\bm{u}'_i|^2}{\gamma_i}
    }{
        \displaystyle\sum_{i=1}^{N_p} w_i
    },
    \qquad
    |\bm{u}'_i|^2
    =
    u_{i,x}'^{\,2}+u_{i,y}'^{\,2}+u_{i,z}'^{\,2}.
\end{equation}

The electron density in the local Eckart frame is
\begin{equation}
    n'_e(\bm{x})
    =
    \frac{n_{e,\mathrm{lab}}(\bm{x})}{\Gamma_E(\bm{x})}.
\end{equation}
Accordingly, the scalar pressure-equivalent electron temperature is
\begin{equation}
    T_{\mathrm{eq}}(\bm{x})
    =
    \frac{\operatorname{tr}\bm{P}'_e(\bm{x})}{3n'_e(\bm{x})}
    \simeq
    \frac{m_ec^2\Gamma_E(\bm{x})}{3}
    \frac{
        \displaystyle\sum_{i=1}^{N_p}
        w_i\frac{|\bm{u}'_i|^2}{\gamma_i}
    }{
        \displaystyle\sum_{i=1}^{N_p} w_i
    },
\end{equation}
\subsection{Details of the PIC simulations presented in the article} \label{Sec:supp_PIC}

All Smilei PIC 2D and 1D simulations employed a target composed of fully ionized Al ions and density $n_{Al} = 100 n_c$ (where $n_c = 1.74 \times 10^{27}~\mathrm{m^{-3}}$ is the critical density), while 3D simulations have $n_{Al} = 50 n_c$ due to computational restrains. The atomic mass of Al is corrected as $A_{\mathrm{Al,corr}} = 27n_{\mathrm{real}}/n_{\mathrm{sim}}$ to compensate for the actual Al density, $n_{\mathrm{real}}$, in the laser-target coupling and to better describe the bulk target expansion. The rear-side contaminant layer consisted of protons with a density of $10\,n_c$ and a thickness of $0.1\,$µm. For the macroparticles, \textit{absorbing} and \textit{thermalize} boundary conditions are imposed along the laser propagation direction, $x$, and along the transverse directions, respectively. \textit{Silver--Müller} boundary conditions are imposed on the electromagnetic fields in all directions. The laser is normally incident and has Gaussian spatial and temporal profiles, an intensity spatial FWHM of $2.8\,$µm, and a wavelength of $0.8\,$µm. The time step is determined by the Courant--Friedrichs--Lewy condition, with the Courant factor set to $0.95$ in all simulations. All other parameters are reported in Table~\ref{tab:simulation_parameters}. The total simulation time and simulation-box dimensions are adjusted according to the laser pulse duration, to ensure that the ratio $E_{\max}/ZT_{e,0}$ reached its plateau, while maintaining a reasonable computational time.

\begin{figure}[t!]
    \centering
    \includegraphics[width=0.85\textwidth]{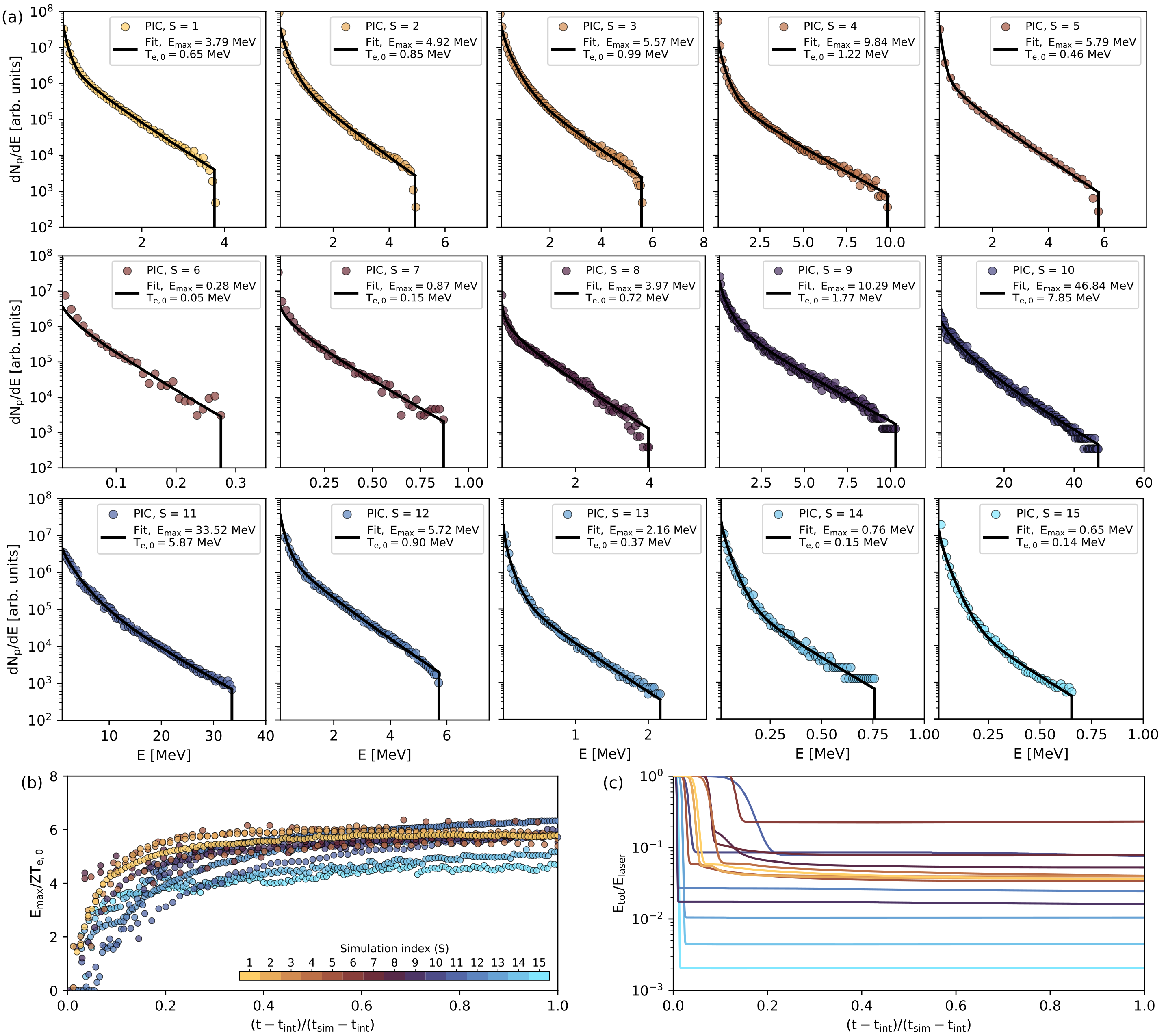}
    \caption{\textbf{PIC results.} \textbf{(a)} Numerical and fitted ion spectra at the end of simulations. Fitted temperatures $T \equiv T_{p} \equiv T_{e,0}$ and maximum energies are reported inside of each legend. Each simulation is identified by the $S$ number as reported in Table \ref{tab:simulation_parameters}. \textbf{(b)} $E_{\max}/ZT_{e,0}$ as a function of normalized time for all simulations. \textbf{(c)} Total energy (particles and fields) normalized over laser energy $E_{\mathrm{tot}}/E_{\mathrm{laser}}$ as a function of normalized time for all simulations.}
    \label{fig:PIC_spectra_end}
\end{figure}

In the panels of Fig. \ref{fig:PIC_spectra_end}(a), the ion spectra obtained at the end of each simulations are reported as color markers, and the fits with two-temperature spectrum (see Eq. \ref{eq:twoT_spectrum}) are superimposed as black lines. For all spectra, the behavior predicted by the model closely reproduces that obtained from the PIC simulations. Fig. \ref{fig:PIC_spectra_end}(b) shows the evolution of the ratio $E_{\max}/ZT_{e,0}$ as a function of the scaled time, relative to the laser–target interaction time $t_{int}$ and normalized to the duration of each simulation. The aim is to show that all trends reach an approximately asymptotic value. The transient evolution from the self-similar solution to the asymptotic value may differ among simulations, as it depends on the simulation dimensionality and on the masses and charge states of the species involved. In Fig. \ref{fig:PIC_spectra_end}(c), the total energy normalized over the laser energy is reported for all simulations as a function of time and adopting the same temporal normalization. After the reflected laser pulses leave the simulation boxes, the total energy remains constant within 2\%, indicating negligible divergence due to numerical heating.
\begin{table}[t!]
\caption{Summary of the main parameters adopted in the simulations. $S$ is the simulation number needed to identify the spectra in Fig. \ref{fig:PIC_spectra_end}; \textit{Dim} stands for the dimensionality; \textit{Cont} indicates the contaminant species; $m_{e,Sim}$ is the electron mass adopted in the simulation; $N_{e-,t}$, $N_{Al,t}$, $N_{e-,c}$ and $N_{I,c}$ are the target electron, target ion, contaminant electron, contaminant ion macroparticles-per-cell, respectively; $L_{x}$, $L_{y,z}$ and $x_{t}$ are the box longitudinal size, box transverse size and front target side initial position; \textit{Res} is the grid resolution, and $t_{sim}$ is the total simulation time.}
\centering
\footnotesize
\scriptsize
\setlength{\tabcolsep}{3pt} 
\begin{tabular}{cccccccccccccccc}
S&\textit{Dim.}&$a_{0}$&$\tau_{I}$ [fs]&$d_{t}$  [$\mathrm{\mu m}$]&\textit{Cont}&$m_{e,Sim}$&$N_{e-,t}$&$N_{Al,t}$&$N_{e-,c}$&$N_{I,c}$&$L_{x}$ [$\mathrm{\mu m}$]&$L_{y,z}$ [$\mathrm{\mu m}$]&$x_{t}$ [$\mathrm{\mu m}$]&\textit{Res} [$\mathrm{\mu m^{-1}}$]&$t_{sim}$ [ps]\\
\midrule
1&2D&10&30&3&$\mathrm{H^+}$&$\mathrm{m_{e}}$&350&150&100&100&83.1&72.5&20&60&1.6\\
2&2D&10&30&1&$\mathrm{H^+}$&$\mathrm{m_{e}}$&350&150&100&100&83.1&72.5&20&60&1.8\\
3&2D&10&30&0.5&$\mathrm{H^+}$&$\mathrm{m_{e}}$&350&150&100&100&83.1&72.5&20&60&1.8\\
4&2D&10&30&3&$\mathrm{H^{1.5+}}$&$\mathrm{m_{e}}$&350&150&100&100&83.1&72.5&20&60&1.1\\
5&2D&10&30&3&$\mathrm{He^{2+}}$&$\mathrm{m_{e}}$&350&150&100&100&83.1&72.5&20&60&2.9\\
6&3D&5&30&1&$\mathrm{H^{+}}$&$\mathrm{m_{e}}$&200&100&200&200&81.1&45&20&40&0.73\\
7&3D&10&30&1&$\mathrm{H^{+}}$&$\mathrm{m_{e}}$&200&100&200&200&81.1&45&20&40&1.1\\
8&3D&20&30&1&$\mathrm{H^{+}}$&$\mathrm{m_{e}}$&200&100&200&200&81.1&45&20&40&1.1\\
9&1D&10&30&1&$\mathrm{H^+}$&$\mathrm{m_{e}}$&800&150&$10^{4}$&$10^{4}$&422.4&-&20&120&9.6\\
10&1D&3.8&200&1&$\mathrm{H^+}$&$\mathrm{m_{e}}$&800&150&$10^{4}$&$10^{4}$&1109&-&108&120&12.4\\
11&1D&2.1&700&1&$\mathrm{H^+}$&$\mathrm{m_{e}}$&800&150&$10^{4}$&$10^{4}$&1079&-&378&120&12.0\\
12&1D&10&30&3&$\mathrm{H^+}$&$0.5\mathrm{m_{e}}$&700&150&$10^{4}$&$10^{4}$&324&-&20&150&9.0\\
13&1D&10&30&3&$\mathrm{H^+}$&$\mathrm{m_{e}}$&700&150&$10^{4}$&$10^{4}$&145&-&20&150&4.1\\
14&1D&10&30&3&$\mathrm{H^+}$&$2\mathrm{m_{e}}$&700&150&$10^{5}$&$10^{5}$&103.1&-&20&150&4.1\\
15&1D&10&30&3&$\mathrm{H^+}$&$4\mathrm{m_{e}}$&700&150&$10^{4}$&$10^{4}$&103.1&-&20&150&7.0\\
\bottomrule
\end{tabular}\label{tab:simulation_parameters}
\end{table}

\subsection{Role of contaminant density in quasi-neutral TNSA expansion} \label{sec:cont_influence}

\begin{figure}[h!]
    \centering
    \includegraphics[width=0.8\textwidth]{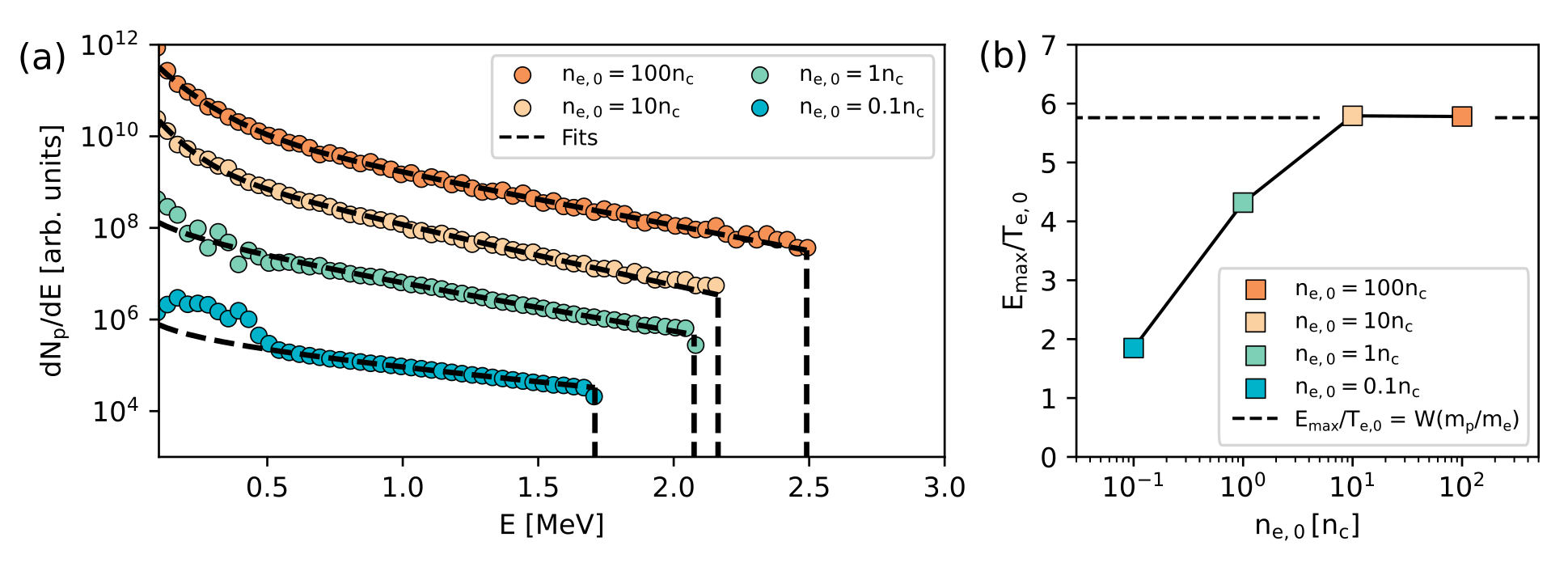}
    \caption{\textbf{Influence of the contaminant density on the quasi-neutral expansion.} \textbf{(a)} Proton energy spectra obtained at the end of the PIC simulations for different initial electron densities $n_{e,0}$ of the contaminant layer. Dashed curves show the spectral fits, while the vertical dashed lines indicate the corresponding maximum proton energies. \textbf{(b)} Normalized maximum proton energy $E_{\max}/T_{e,0}$ as a function of $n_{e,0}$. The horizontal dashed line denotes the closure prediction $W(m_p/m_e)\simeq5.76$. Agreement is recovered at high density, whereas the progressive reduction of $E_{\max}/T_{e,0}$ at low density indicates the breakdown of the quasi-neutral expansion assumption.}
    \label{fig:PIC_cont_scan}
\end{figure}

The quasi-neutral adiabatic expansion model presented above assumes that most of the expanding plasma remains quasi-neutral, with charge separation confined to a comparatively thin sheath at the expansion front. To test this assumption, an additional set of PIC simulations is performed by varying the initial electron density $n_{e,0}$ of the proton contaminant layer while keeping the other simulation parameters unchanged (i.e., the same values for simulation $S=13$ in Table \ref{tab:simulation_parameters}). The resulting proton spectra are shown in Fig.~\ref{fig:PIC_cont_scan}(a), together with the corresponding fits and maximum proton energies.

For $n_{e,0}=10\,n_c$ and $100\,n_c$, the normalized cutoff energy approaches the theoretical prediction $E_{\max}/T_{e,0} = W(m_p/m_e)\simeq 5.76$, as shown in Fig.~\ref{fig:PIC_cont_scan}(b). Conversely, the ratio decreases to approximately $4.3$ for $n_{e,0}=n_c$ and $1.8$ for $n_{e,0}=0.1n_c$. Thus, although an approximately exponential high-energy tail can still be identified, its cutoff is no longer described by the quasi-neutral expansion model at sufficiently low contaminant densities. This departure can be understood in terms of the initial electron Debye length,
\begin{equation}
    \lambda_{D,0} =\sqrt{\frac{\varepsilon_0 T_{e,0}}{e^2 n_{e,0}}}\;.
\end{equation}
As the contaminant density is reduced, $\lambda_{D,0}$ becomes progressively comparable with the characteristic
length scale of the expanding proton layer. The electric field can then penetrate a significant fraction of the plasma, and charge separation is no longer restricted to a thin front region. Note that the transition observed between $n_{e,0}=n_c$ and $10\,n_c$ is specific to the temperature and geometrical scales considered here and should therefore not be interpreted as a universal density threshold. More generally, the relevant validity condition is $\lambda_{D,0}/R_0\ll1$, where $R_0$ is the characteristic scale of the contaminant layer at the onset of the expansion. 

\subsection{Comparison between literature data and ponderomotive scaling} \label{sec:Methds_Pondermotive}

\begin{figure}[h!]
    \centering
    \includegraphics[width=0.7\textwidth]{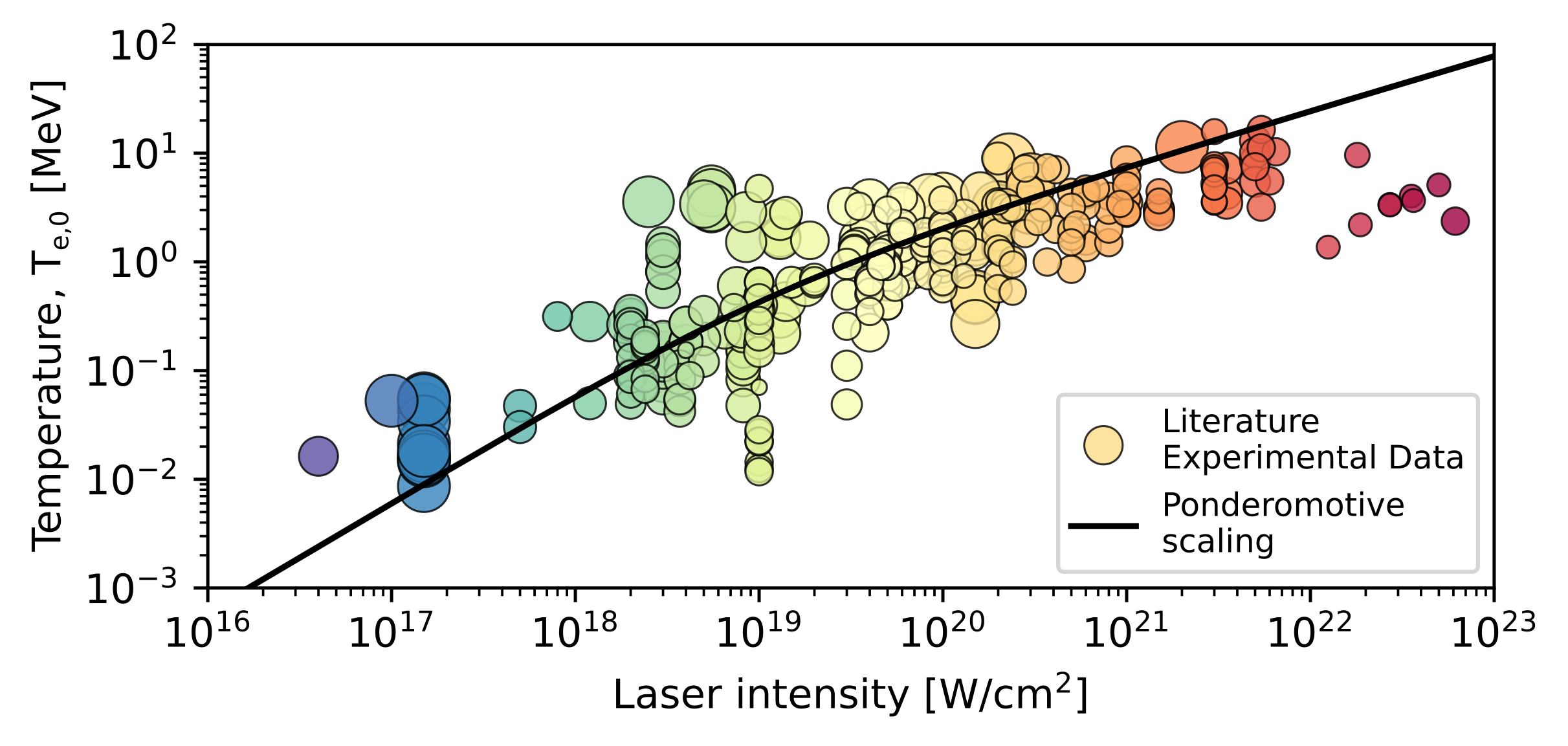}
    \caption{\textbf{Comparison between laser intensities and electron temperatures obtained by fitting experimental spectra and the analytical ponderomotive scaling.} The marker size is proportional to the logarithm of the laser pulse duration and the color is associated with the laser intensity.}
    \label{fig:Liter_rev_PS}
\end{figure}

The electron temperatures $T_{e,0}$ inferred from the fit of the proton spectra are compared with the ponderomotive electron-temperature scaling \cite{Wilks1992} in Fig. \ref{fig:Liter_rev_PS} evaluated as:
\begin{equation}
T_{e,0} = m_ec^2 \left( \sqrt{1+\frac{a_0^2}{2}}-1 \right),
\end{equation}
with  normalized laser amplitude $a_0 = 0.86\times10^{-9}\times\lambda_{0}[\mathrm{\mu m}] \sqrt{I_L[\mathrm{W/cm^{2}}]}$ and $m_ec^2=0.511~\mathrm{MeV}$.
To ensure consistency with the assumptions underlying the adopted expression, only experiments performed with linearly polarized laser pulses, $\sim0.8$~$\mu\mathrm{m}$ wavelength and conventional single-layer targets are retained \cite{Osvay2026, Dover_2020, Schollmeier2007, prasad2011proton, NOAMANULHAQ2018191, Hornung2020, Filippov2026, Brenner_2011, Baccou_2015, Gopal_2016, Sedov2019, Schwoerer2006, kar2016guided, dover2023enhanced, Higginson2018, MillnCallado2026, kroll2022tumour, obst2017efficient, Khaghani2017, Antici_2017, Kaymak_2019, brack2020spectral, vallieres2021enhanced, gizzi2021enhanced, Wilson_2022, singh2022low, Pe_as_2024, Tochitsky_2025, Wang2025, Dalui2014, Dalui_2015, Lbcke2017, Murakami_2001, McKenna_2002, fritzler2003proton, Kishimura2004, Oishi_2005, Fukumi_2005, neely2006enhanced, Fuchs2007_PoP_2, Yogo2007, Flippo2008, Nishiuchi2008, Flippo2008_RevSciInst, Lee_2009, Hou_2009, Gaillard_2011, Choi2011, Morrison20123695061, Dollar2013, green2014high, Su2014, dover2017scintillator, Ferri2018, Batani2018, Afshari2020, Ebert2020, Geng2020, Martinez2021, Schmitz2022, L_cz_2022, Kojima2023, Gonzalez_Izquierdo2024, Huault2024PoP, Cernaianu2025, Scisci__2025, Yao_2025, Lacoste_2025, Smith2026, Eftekhari_Zadeh2026, OKIHARA2002, geng2018generating, Kanasaki2016ThePE, fang2016different, Lu_2015, Tata_2024, Kraft_2018, Sommer_2018, Tayyab_2019, McIlvenny2020, Krishnamurthy_2023, Burza2011, poole2018laser, Morrison_2018, prencipe2021efficient, Tan_Zhi_Xin_2010, Snchez2018, Seimetz_2016, Bellido_2017, Spencer2003ExperimentalSO, McKenna2004PhysRevE, Yogo2008, Willingale2009, dollar2012finite, PhysRevLett_116_205002, Snavely2000, kaluza2004influence, Fuchs2007_PoP, McKenna2005084801, Gizzi2020PhysRevRe, PhysRevResearch_7_023190, NoamanulHaq2017, Yan_2024, Salvadori_2024, Lee_2008, Tayyab_2014, Markey_2010, G_de_2017, Maksimchuk_2000, Matsukado_2003, Keppler_2022, Hoffmeister_2013, Margarone_2015, Mirani2025, bhutwala2020development, Maksimchuk2004, TerAvetisyan2006, Borghesi_2006, jiang2023generation, Ogura2012, CULFA_2017, Yao2024EnhancedEC, Cohen2026, Jiao2026}. Since both the laser intensity and the extracted temperature span several orders of magnitude, the agreement is evaluated through the coefficient of determination in logarithmic space. The comparison yields $R_{\log}^2=0.54$. Despite the substantial dispersion of the experimental data, the ponderomotive scaling crosses the central region of the data distribution and reproduces its overall intensity-dependent trend. The agreement with the ponderomotive scaling supports the interpretation that, over the range of laser-pulse durations considered, the TNSA proton spectra result from an adiabatic expansion process. This dispersion is consistent with the heterogeneous experimental conditions represented in the literature dataset and indicates that laser intensity alone does not fully determine the slope of the proton spectrum. The overall discrepancy for $I < 10^{18}$ $\mathrm{W/cm^2}$ and $I > 10^{22}$ $\mathrm{W/cm^2}$ can be ascribed to non-negligible resonant and vacuum heating \cite{cui2013laser} and significant radiative damping \cite{pandit2017ponderomotive}, respectively. The remaining dispersion can be attributed to the fact that the ponderomotive scaling does not explicitly account for the target-dependent electron-heating dynamics, which are influenced by several parameters (e.g., target thickness and pre-plasma conditions). By contrast, in the proposed relation between $E_{\max}$ and $T_{e,0}$, these effects are already incorporated into the experimentally inferred temperature.

\bibliographystyle{unsrtnat}
\bibliography{references} 
\end{document}